\documentclass[aps,prd,twocolumn,superscriptaddress,10pt,floatfix]{revtex4-1}

\usepackage{amsmath,amssymb}
\usepackage{graphicx}
\usepackage{tikz}
\usepackage{amsmath}          
\usepackage[dvipsnames]{xcolor} 
\usepackage{verbatim}
\usepackage{enumitem}

\usetikzlibrary{calc,positioning}
\newcommand{\dlog}{\operatorname{d}\!\log}
\newcommand{\precdot}{\prec \! \cdot}
\newcommand{\preccdot}{\prec \! \! \cdot}
\newcommand{\precccdot}{\prec \! \!  \! \cdot}

\tikzset{
  external/.style={draw=black, thick},
  internal/.style={draw=black, thick},
  vertex/.style={circle, fill=black, inner sep=1.7pt},
  momentum/.style={font=\small},
  variable1/.style={font=\small}
}

\begin{document}

\title{Flowing down the dual cosmological polytope}

\author{Ross Glew}
\email{r.glew@ias.edu}
\affiliation{School of Natural Sciences, Institute for Advanced Study, Princeton, New Jersey 08540, USA}

\author{Francisco Vaz\~ao}
\email{fvvazao@ias.edu}
\affiliation{School of Natural Sciences, Institute for Advanced Study, Princeton, New Jersey 08540, USA}
\affiliation{University of Pennsylvania, Philadelphia, Pennsylvania 19104, USA}

\begin{abstract}
We show how the rules of the kinematic flow --- the differential equations satisfied by the wavefunction coefficients of conformally coupled scalars in power-law FRW cosmologies --- emerge directly from the geometry of the cosmological polytope. We also propose a closed combinatorial formula for the wavefunction symbol as a sum over flags of faces of the dual cosmological polytope, valid to all orders in an $\epsilon$ expansion around the de Sitter limit. 
\end{abstract}

\maketitle

\section{Introduction}
\label{sec:introduction}
The wavefunction coefficients for conformally coupled scalars in power-law FRW cosmologies are twisted integrals of their flat-space counterparts \cite{CosmoPolys,Cosmohedron,Anninos:2014lwa,Arkani-Hamed:2018kmz,
DiffEq_CosmoCorr,KinFlow,De:2023xue,Grimm:2024mbw,He:2024olr,Hang:2024xas,Baumann:2024mvm,De:2024zic,Capuano:2025ehm,Hang:2026men,
GeometryCosmoCorr,Benincasa:2024lxe,Goodhew:2020hob,CosmoReview,IRSub,MelvillePajer,PajerUnitarityLocality,GoodhewCutCosmoCorr,CosmoSMatrix,Sachs2,CosmoTreeTheo,Meltzer,Bittermann,CespedesScott,Sachs3,Thavanesan:2025kyc,Goodhew:2024eup,Forcey:2025voc,Glew:2025ypb,HiddenZerosWF,Ardila-Mantilla:2026cbo,Benincasa:2025uie,Glew:2025otn,Glew:2025ugf,Raman:2025tsg,Xianyu:2025lbk,Benincasa:2019vqr,Fan:2024iek,Figueiredo:2025daa,Figueiredo:2026tcj,Zhu:2026xil,Glew:2025arc,Glew:2026von,Arkani-Hamed:2025mce}. Explicitly, one integrates the flat-space coefficient over positive shifts of the site energies as 
\begin{equation}
 \Psi_G^{(\boldsymbol\alpha)}(X,Y)=
 \int_{\mathbb R_+^n}\prod_v(\mathrm{d}\omega_v\,\omega_v^{\alpha_v})\,
 \psi_G^{\mathrm{flat}}(X+\omega,Y).
\end{equation}
Diagram by diagram, these coefficients satisfy a system of differential equations known as the \emph{kinematic flow}, with remarkable combinatorial properties~\cite{DiffEq_CosmoCorr,KinFlow,De:2023xue,Grimm:2024mbw,He:2024olr,Hang:2024xas,Baumann:2024mvm,De:2024zic,Capuano:2025ehm,Hang:2026men}. In an appropriate basis of master integrals, the system becomes block diagonal, with sectors indexed by edge subsets of the Feynman graph. Within each block, the nonzero off-diagonal entries of the connection matrix encode codimension-one face inclusions of a graphical zonotope~\cite{Baumann:2025qjx,Glew:2025ypb}.

The flat-space wavefunction computes the canonical function of the cosmological polytope \cite{CosmoPolys}. This polytope is constructed by assigning a triangle $\boldsymbol{\Delta}_e$ to each edge of the Feynman graph. The three edge midpoints of $\boldsymbol{\Delta}_e$ represent the two endpoint sites and the edge itself. Identifying midpoints corresponding to shared sites and taking the convex hull of the glued triangles gives the cosmological polytope. This suggests
asking whether the basis of integrals and the rules of the kinematic flow
can be read directly from the cosmological polytope. Doing so would extend the role of positive geometry from the integrand to the integrated functions through the differential equations they satisfy.

In this letter, we show that the basis of integrals of the kinematic flow corresponds to a subset of faces of the cosmological polytope. To identify this subset, we use the fact that only the site energies are twisted in the definition of the cosmological wavefunction. We record this by marking the corresponding triangle midpoints as twist points. For generic twists, the relevant faces have a remarkably simple characterization. A face labels a basis function precisely when it contains at least one vertex from every edge triangle and none of the marked twist points.

The corresponding basis function is the twisted Laplace integral over the dual normal cone of the face. The off-diagonal terms couple it only to basis functions associated with codimension-one boundaries of this cone. The letters appearing in the connection matrix also have a geometric interpretation: their zero hyperplanes are spanned by the selected face and appropriate subsets of the twist points. The rules of the kinematic flow thus follow directly from boundary operations in the Laplace representation.

We use this connection to study the symbol of the wavefunction. Setting all site twists equal to $\epsilon$, we consider an expansion around $\epsilon=0$ whose leading term is the de Sitter symbol. We propose a formula for the symbol to all orders in $\epsilon$ as a sum over flags of faces of the dual cosmological polytope. This reproduces the known de Sitter result at leading order and gives a closed combinatorial expression for every higher-order symbol.

\begin{figure*}
\centering
\includegraphics[scale=1.13]{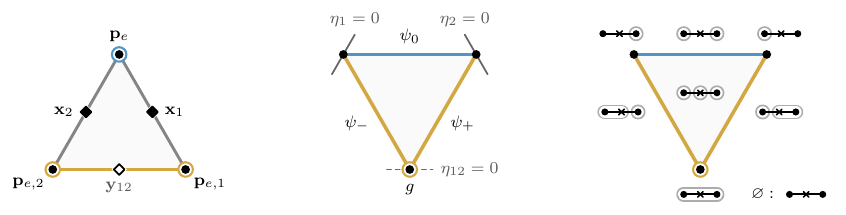}
\caption{Left: the two-site cosmological polytope, with marked site
midpoints $\mathbf x_1,\mathbf x_2$ shown as filled diamonds and the
unmarked midpoint $\mathbf y_{12}$ as an open diamond.
Centre: its projective dual in the slice $\eta_1+\eta_2+\eta_{12}=2$.
The marked midpoints become the lines $\eta_1=0$ and $\eta_2=0$,
each meeting the dual triangle at a vertex. The dashed grey line
$\eta_{12}=0$ is dual to $\mathbf y_{12}$.
The three coloured edges and the lower vertex carry
$\psi_0,\psi_\pm$, and $g$; their corresponding primal faces are
highlighted with matching colours.
Right: the same dual triangle with faces labelled by acyclic partitions.}
\label{fig:two-chain-cosmo}
\end{figure*}

\section{Wavefunction and the Cosmological Polytope}
Our object of interest is the vacuum wavefunction for massless scalars in Minkowski spacetime with polynomial interactions. It is the transition amplitude from the vacuum in the asymptotic past to a field configuration $\Phi$ at $\eta=0$:
\begin{equation}
 \Psi[\Phi]=\mathcal N
 \int_{\varphi(\eta=0,\mathbf x)=\Phi(\mathbf x)}
 \mathcal D\varphi\,e^{iS[\varphi]},
 \label{eq:vacuum-wavefunctional}
\end{equation}
with action $S$ and the usual vacuum $i0$ prescription in the asymptotic past. One can expand it around the semi-classical limit to obtain each order as a collection of Feynman graphs. However, our starting point will be a geometric definition of the wavefunction coefficient for an individual Feynman graph.

For a connected graph $G$, let $V$ be its set of vertices, or sites, and $E$ its set of edges, with $n=|V|$ and $m=|E|$ \footnote{We consider connected graphs with at least one edge and exclude graphs containing one-cycles.}. Let $X_v$ denote the total external energy entering the site $v$, and $Y_e$ the internal energy carried by edge $e$. Choose a basis \(\{\mathbf{x}_v,\mathbf{y}_e\}\) of \(\mathbb R^{|V|+|E|}\), with one vector \(\mathbf{x}_v\) for each site and one vector \(\mathbf{y}_e\) for each edge. The \textit{cosmological polytope} $\mathcal P_G\subset\mathbb P^{|V|+|E|-1}$ is defined as the convex hull  of the following three vertices for each edge $e=uv$
\begin{equation}
{\rm Vert}(\boldsymbol{\Delta}_e) =
\left\{
\begin{aligned}
\mathbf{p}_e
    &= +\mathbf{x}_u+\mathbf{x}_v-\mathbf{y}_e,\\
\mathbf{p}_{e,u}
    &= +\mathbf{x}_u-\mathbf{x}_v+\mathbf{y}_e,\\
\mathbf{p}_{e,v}
    &= -\mathbf{x}_u+\mathbf{x}_v+\mathbf{y}_e
\end{aligned}
\right\}.
\label{eq:vertices}
\end{equation}
Each edge therefore defines a triangle $\boldsymbol\Delta_e$ with edge midpoints $\{\mathbf{x}_u,\mathbf{x}_v,\mathbf{y}_e\}$, as illustrated in figure~\ref{fig:two-chain-cosmo}. Triangles associated with  graph edges sharing a site $v$ are glued by identifying their corresponding midpoints $\mathbf{x}_v$. The cosmological polytope is simply the convex hull of these glued triangles. This gluing for the one-loop bubble is shown in figure~\ref{fig:bubble}.

Let $C_G=\operatorname{pos}(\mathcal P_G)$ be the cone generated by the vertices of $\mathcal P_G$, and $C_G^\vee$ its dual cone. At the energy point $\mathcal Y=\sum_vX_v\mathbf{x}_v+\sum_eY_e\mathbf{y}_e$, the canonical function admits a Laplace representation proportional to the flat-space wavefunction coefficient $\psi_G^{\mathrm{flat}}$ for $G$ \footnote{For loop graphs, $\psi_G^{\mathrm{flat}}$ is the integrand of the loop-momentum integral.}
\begin{equation}
 \mathcal{C}_G(\mathcal{Y})=\int_{C_G^\vee}\mathrm{d}^{|V|+|E|}\eta\,e^{-\lambda(\mathcal{Y})}
 =2^{|E|}\psi_G^{\mathrm{flat}}(X,Y),
 \label{eq:canonical-laplace}
\end{equation}
where $\eta=(\eta_v,\eta_e)$ are dual variables to $(X_v,Y_e)$, so that $\lambda(\mathcal{Y})=\sum_{v\in V}\eta_v X_v + \sum_{e\in E}\eta_e Y_e$. As shown in \cite{Time}, integrating out the edge variables recovers the usual Feynman time integrals.

For conformally coupled scalars with cubic interactions in four dimensions, a power-law scale factor $a(\eta)\propto(-\eta)^{-1-\epsilon}$ gives the site twists $\alpha_v=\epsilon$, with de Sitter space corresponding to $\epsilon=0$. We allow independent twists $\alpha_v$ and adopt the energy-integral normalization
\begin{equation}
 \Psi_G^{(\boldsymbol\alpha)}(X,Y)=
 \int_{\mathbb R_+^n}\prod_v(\mathrm{d}\omega_v\,\omega_v^{\alpha_v})\,
 \psi_G^{\mathrm{flat}}(X+\omega,Y).
 \label{eq:frw-shift}
\end{equation}
Writing $\eta_v=\lambda(\mathbf{x}_v)$ and $\Gamma_G(\boldsymbol\alpha)=\prod_v\Gamma(1+\alpha_v)$, where the physical value of $\alpha_v$ depends on the cosmology in consideration and the number of states attached to the vertex, performing the energy-shift integrals gives:
\begin{equation}
 \Psi_G^{(\boldsymbol\alpha)}=
 \frac{\Gamma_G(\boldsymbol\alpha)}{2^m}
 \int_{C_G^\vee} \prod_{v} \frac{d \eta_v \, e^{- \eta_v X_v}}{\eta_v^{1+\alpha_v}} \prod_e d \eta_e \, e^{-\eta_e Y_e}.
 \label{eq:twisted-laplace}
\end{equation}
We initially take $Y_e>0$, $X_v>\sum_{e\ni v}Y_e$, and $-1<\operatorname{Re}\alpha_B<0$ for each connected block $B$, with $\alpha_B=\sum_{v\in B}\alpha_v$. These sufficient conditions permit the interchanges of integration and the boundary manipulations below. Individual face periods can diverge at zero twist: the de Sitter limit is taken after forming the physical combination.

The normalized wavefunction coefficient is defined as 
\begin{equation}
\tilde{\Psi}_G^{(\boldsymbol\alpha)}
=
\frac{\prod_{e\in E}(2Y_e)}{\Gamma_G(\boldsymbol\alpha)}
\Psi_G^{(\boldsymbol\alpha)}.
\end{equation}
We now take a detailed look at the two-site chain.
\section{Two-site example}
The cosmological polytope for the two-site chain is the triangle in
$\mathbb{P}^2$ shown in the left panel of
figure~\ref{fig:two-chain-cosmo}, with vertices
\begin{equation}
 \mathbf{p}_e=(1,1,-1),\quad \mathbf{p}_{e,1}=(1,-1,1),\quad
 \mathbf p_{e,2}=(-1,1,1). \notag
\end{equation}
Its marked twist points $\mathbf{x}_1$ and $\mathbf{x}_2$ are shown
as filled diamonds. In dual coordinates
$\eta=(\eta_1,\eta_2,\eta_{12})$, where
$\eta_i=\lambda(\mathbf{x}_i)$ and
$\eta_{12}=\lambda(\mathbf{y}_{12})$, positivity on these vertices gives
\begin{equation}
C^\vee_G =
\{ \eta:\eta_1,\eta_2\geq0,\;
|\eta_1-\eta_2|\leq\eta_{12}\leq\eta_1+\eta_2 \}.
\label{eq:p2-dual}
\end{equation}
 The slice $\eta_1+\eta_2+\eta_{12}=2$ of the dual cone is illustrated in the middle panel of figure~\ref{fig:two-chain-cosmo}. Specializing \eqref{eq:twisted-laplace} to the two-site chain gives
\begin{equation}
\tilde{\Psi}_{2}^{(\boldsymbol\alpha)}
=Y\int_{C_G^\vee}d^3\eta\;
\frac{e^{-\eta_1X_1-\eta_2X_2-\eta_{12}Y}}
{\eta_1^{1+\alpha_1}\eta_2^{1+\alpha_2}}.
\label{eq:two-site-int}
\end{equation}
Following the logic of \cite{Time}, we can now integrate out the edge coordinate, reducing this expression
to a signed sum of boundary integrals.
\\ \\
{\bf Integrating edges --- }
Since the twist factor is independent of $\eta_{12}$,
we can write
\begin{equation}
\begin{aligned}
\tilde{\Psi}_{2}^{(\boldsymbol\alpha)}
&=-\int_{C_G^\vee}d^3\eta\;
\partial_{\eta_{12}}\left(
\frac{e^{-\eta_1X_1-\eta_2X_2-\eta_{12}Y}}
{\eta_1^{1+\alpha_1}\eta_2^{1+\alpha_2}}\right).
\end{aligned}
\end{equation}
The total derivative localizes the integral to the three
codimension-one faces of the dual cone, each dual to a vertex
of the edge triangle. The upper boundary contributes $-\psi_0$,
while the lower boundary contributes $\psi_+$ or $\psi_-$
according to the ordering of $\eta_1$ and $\eta_2$.
With signs determined by the integration endpoints, this gives
\begin{align}
\tilde{\Psi}_{2}^{(\boldsymbol\alpha)}
=\psi_++\psi_--\psi_0,
\end{align}
where
\begin{equation}
\begin{aligned}
\psi_+&=\int_{\eta_1>\eta_2>0}
\frac{d\eta_1\,e^{-\eta_1(X_1+Y)}}{\eta_1^{1+\alpha_1}}
\frac{d\eta_2\,e^{-\eta_2(X_2-Y)}}{\eta_2^{1+\alpha_2}},\\
\psi_-&=\int_{\eta_2>\eta_1>0}
\frac{d\eta_1\,e^{-\eta_1(X_1-Y)}}{\eta_1^{1+\alpha_1}}
\frac{d\eta_2\,e^{-\eta_2(X_2+Y)}}{\eta_2^{1+\alpha_2}},\\
\psi_0&=\int_{\eta_1,\eta_2>0}
\frac{d\eta_1\,e^{-\eta_1(X_1+Y)}}{\eta_1^{1+\alpha_1}}
\frac{d\eta_2\,e^{-\eta_2(X_2+Y)}}{\eta_2^{1+\alpha_2}}.
\end{aligned}
\end{equation}
These are integrals over the dual facets corresponding to
$\mathbf p_{e,2}$, $\mathbf p_{e,1}$ and $\mathbf p_e$,
respectively. Projectively, $\psi_+$ and $\psi_-$ are carried
by the right and left sloping edges in the middle panel of
figure~\ref{fig:two-chain-cosmo}, while $\psi_0$ lies on the
upper edge. The letters $X_i\pm Y$ arise as the coefficients
of the site coordinates $\eta_i$ when the Laplace exponent
is restricted to these facets. This recovers the time-integral
decomposition of~\cite{Baumann:2025qjx}.

The same procedure applies to a general graph. The identity
\begin{equation}
\left(\prod_{e\in E}Y_e\right)e^{-\lambda(\mathcal Y)}
=
(-1)^m\left(\prod_{e\in E}\partial_{\eta_e}\right)
e^{-\lambda(\mathcal Y)}
\end{equation}
allows the integrand to be written as a mixed total derivative
in the untwisted edge coordinates. Evaluating these derivatives
localizes the integral to intersections of dual facets,
specified by choosing a vertex
$\mathbf q_e\in\operatorname{Vert}(\boldsymbol\Delta_e)$
from each edge triangle such that
$\operatorname{conv}\{\mathbf q_e:e\in E\}$
is a face of $\mathcal P_G$. We therefore identify the source functions of the kinematic flow with
\begin{quote}
\itshape
faces of the cosmological polytope containing exactly one vertex from every edge triangle.
\end{quote}
Having identified these source functions as twisted Laplace
integrals over dual normal cones, we now study how the system
closes under the kinematic derivative.
\\ \\
{\bf Completing the basis --- }
One can now study how the kinematic derivative $\mathrm d=\sum_v\mathrm dX_v\,\partial_{X_v}+\sum_e\mathrm dY_e\,\partial_{Y_e}$ acts on these face integrals. For any of the face integrands $f=\prod_{j=1}^2\eta_j^{-1-\alpha_j}e^{-\sum_j\eta_j\ell_j}$ defining $\psi_\pm$ and $\psi_0$, we have
\begin{equation}
    \ell_i\partial_{\ell_i}f
    =\alpha_i f+\partial_{\eta_i}(\eta_i f)\, .
    \label{eq:face-euler}
\end{equation}
The first term on the right gives the function itself multiplied by its twist. The second is a total derivative and gives the flux through the boundaries of its integration cone. The boundary $\eta_1=\eta_2$ appears only for $\psi_\pm$ and produces one additional function: it is the common lower dual vertex where the two sloping dual edges meet in figure~\ref{fig:two-chain-cosmo}. For example, if $f_+$ is the integrand of $\psi_+$, its boundary weight is
\begin{equation}
    \left.\eta_1 f_+\right|_{\eta_1=\eta_2=\eta}
    =\frac{e^{-\eta(X_1+X_2)}}{\eta^{1+\alpha_1+\alpha_2}}\, .
\end{equation}
Thus, the boundary term combines the twists and contributes with unit coefficient. Calling the resulting function $g$, we have
\begin{equation}
    g = \int_{\eta>0}d\eta \frac{e^{-\eta(X_1 + X_2)}}{\eta^{1+\alpha_1+\alpha_2}}\, ,
\end{equation}
which corresponds to the scattering facet, the bottom (yellow) edge in the left panel of figure~\ref{fig:two-chain-cosmo}, supported on the hyperplane $\ell_{12}=X_1+X_2=0$. Its dual cone is the ray $\eta_1=\eta_2=\eta$, $\eta_{12}=0$, which becomes the vertex labeled $g$ in the middle panel after projectivization. The boundary term vanishes at both radial endpoints: at zero it scales as $\eta^{-\alpha_1-\alpha_2}$ in our convergence region, and at infinity it decays exponentially. Thus $g$ generates no further functions. Geometrically, the integration ray projectivizes to a vertex, so there are no further projective boundaries.

At a terminal site boundary $\eta_v=0$, the boundary
term carries a factor $\eta_v^{-\alpha_v}$ and vanishes for
$\operatorname{Re}\alpha_v<0$. This explains why the completion
excludes faces containing marked twist points:
a face containing $\mathbf{x}_v$ has its entire dual normal
cone in the hyperplane $\lambda(\mathbf{x}_v)=0$, and the
corresponding boundary does not generate another function.
The full basis therefore corresponds to
\begin{quote}
\itshape
faces of the cosmological polytope containing at least one
vertex from every edge triangle and none of the marked
twist points.
\end{quote}
In the left panel of figure~\ref{fig:two-chain-cosmo}, the two
gray edges contain the marked midpoints, and their dual
vertices lie on the lines $\eta_1=0$ and $\eta_2=0$ in the
middle panel. An allowed dual face may still meet these lines
along its boundary: the blue edge carrying $\psi_0$ touches
both vertices, whose vanishing boundary contributions
generate no new functions.

To see the geometric meaning of a letter, take $\lambda$ in
the dual normal cone of a face $F$ that labels a basis function, so that $\lambda$ vanishes
on $F$. The Laplace exponent is
$\lambda(\mathcal Y)=\sum_J\eta_J\ell_J(\mathcal Y)$,
where $J$ labels a block of site midpoints with a common dual
coordinate $\lambda(\mathbf{x}_i)=\eta_J$ for $i\in J$.
For $g$, there is one block $J=\{1,2\}$ with coordinate
$\eta_J=\eta$, distinct from the edge coordinate $\eta_{12}$.
For every $Z\in F$, $\lambda(Z)=0$ throughout the dual normal
cone. Since the block coordinates are independent, this
implies $\ell_J(Z)=0$ for every block $J$, so each letter
vanishes on $F$. It also vanishes on the marked midpoints
outside its block. Thus, its zero hyperplane is spanned by
$F$ and the midpoints $\mathbf{x}_{i\notin J}$.
For $\psi_0$, these hyperplanes support the two gray edges
through $\mathbf p_e$ in the left panel of
figure~\ref{fig:two-chain-cosmo}, giving the letters $X_1+Y$
and $X_2+Y$. There is one letter for each independent
$\eta_J$, so the number of letters equals the codimension
of $F$ in the cosmological polytope.

Finally, writing $\ell_i^\pm=X_i\pm Y$ and defining their logarithmic one-forms by
\begin{equation}
 L_i^\pm=\frac{\mathrm{d} X_i\pm\mathrm{d} Y}{X_i\pm Y}
 =\mathrm{d}\log\ell_i^\pm,\qquad
 L_{12}=\mathrm{d}\log\ell_{12},
 \label{eq:kinematic-forms}
\end{equation}
the differential equations are then the following:
\begin{align}
 \mathrm{d}\psi_0={}&(\alpha_1 L_1^++\alpha_2 L_2^+)\psi_0,\notag\\
 \mathrm{d}\psi_+={}&(\alpha_1 L_1^++\alpha_2 L_2^-)\psi_+
 +(L_2^--L_1^+)\;g,\notag\\
 \mathrm{d}\psi_-={}&(\alpha_1 L_1^-+\alpha_2 L_2^+)\psi_-
 +(L_1^--L_2^+)\;g,\notag\\
 \mathrm{d} g={}&(\alpha_1+\alpha_2)L_{12}\;g.
 \label{eq:full-system}
\end{align}
Thus, the differential equations are entirely determined geometrically. The diagonal coefficients are sums of twists multiplying the corresponding logarithmic one-forms, whose letters are given by the hyperplanes described above. The off-diagonal coefficients come from codimension-one boundaries of the dual normal cone, corresponding to containing primal faces of one higher dimension. Figure~\ref{fig:two-chain-cosmo} makes these couplings visible: both sloping dual edges meet $g$, while the upper edge $\psi_0$ has only endpoints on the twist hyperplanes and hence no merger term. Each merger coefficient is the difference of the logarithmic one-forms for the two merging blocks; their hyperplanes do not contain the enlarged primal face. The relative signs follow from the orientation of the integration boundary. For example, for $\psi_+$ the boundary is a lower endpoint in $\eta_1$ and an upper endpoint in $\eta_2$, giving $-L_1^++L_2^-$.

With this we conclude our two-site example. It illustrates how the cosmological polytope, together with the twists and normalization, fixes the structure of the differential equations and gives a geometric origin for kinematic flow and the diagrammatic rules described in Refs.~\cite{Baumann:2025qjx,Glew:2025ypb}.

\section{Kinematic flow}
We now describe the kinematic flow for connected graphs. For tree graphs the differential equations govern the corresponding wavefunction coefficients. For loop graphs they govern the integrands for the remaining spatial loop-momentum integrations. The two-site example of the previous section illustrates the general structure of the differential equations found in~\cite{Baumann:2025qjx}. We refer to that work for details and focus here on how each element of the kinematic flow connects to the geometry of the cosmological polytope.

\begin{figure}[tbp]
\centering
\raisebox{-0.5\height}{%
    \includegraphics[scale=0.6]{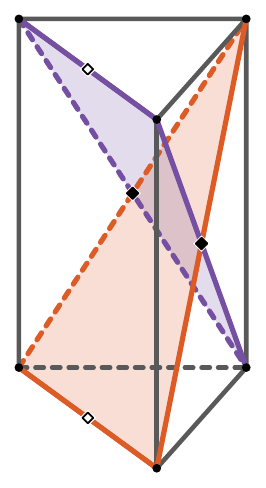}%
}
\raisebox{-0.5\height}{%
    \includegraphics[scale=0.6]{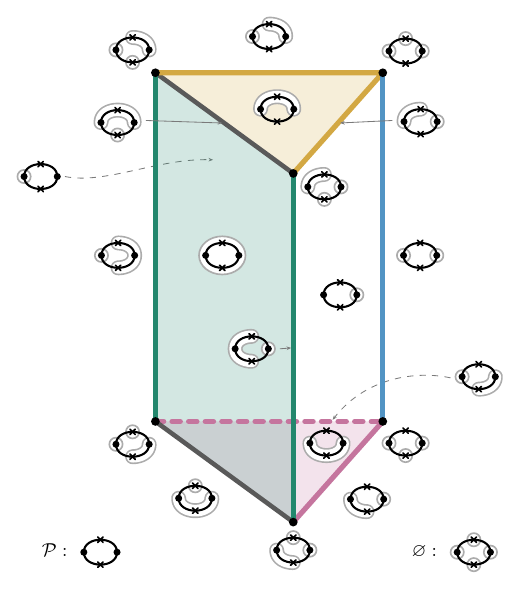}%
}
\caption{Left. The one-loop bubble cosmological polytope as the convex hull 
of two triangles. Filled diamonds mark the shared twist points;
open diamonds mark the remaining edge midpoints. Right. Faces are labeled by acyclic partitions. Those that avoid the marked twist points and contain at least one vertex from every edge triangle are highlighted.}
\label{fig:bubble}
\end{figure}

A key observation is that the tubing notation used to label basis elements of the kinematic flow extends to the full face poset of the cosmological polytope \cite{DiffEq_CosmoCorr}. It uses the augmented graph $\tilde{G}$, obtained from $G$ by inserting an additional node on each edge, for example
\begin{align}
\tilde{P}_2 = \vcenter{\hbox{\includegraphics[scale=1.2]{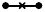}}} \qquad \tilde{C}_2=\vcenter{\hbox{\includegraphics[scale=1.2]{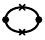}}}.
\end{align}
To distinguish the augmented graph from $G$, we refer to its vertices and edges as nodes and links, respectively. This way we may refer to vertex-nodes $\bullet$ and edge-nodes $\times$ separately. The links $\bullet \! \! - \! \!\! \times$ and $\times \! \! \! - \! \!\bullet$ obtained by subdividing an edge $\bullet \! \! - \! \! \bullet$ inherit its energy label $Y_{\bullet- \! \times}=Y_{\times \! -\bullet}=Y_{\bullet-\bullet}$. 
\\ \\
{\bf Cosmological polytope faces --- }
A tube $t$ is a non-empty connected subset of nodes of $\tilde G$. We depict tubes by encircling all nodes and links of the corresponding induced subgraph. In particular, the following diagrams do \emph{not} represent tubes, since they omit a link between enclosed nodes
\begin{align}
\vcenter{\hbox{\includegraphics[scale=1.2]{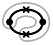}}} \quad \vcenter{\hbox{\includegraphics[scale=1.2]{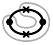}}} \quad \vcenter{\hbox{\includegraphics[scale=1.2]{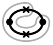}}} \quad \vcenter{\hbox{\includegraphics[scale=1.2]{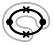}}}.
\end{align}
Given a collection $\tau$ of tubes, we define its support and complement as 
\begin{align}
s_\tau=\bigcup_{t\in\tau}t, \qquad \bar{s}_\tau = (V \cup E) \setminus s_\tau.
\end{align}
The faces of the cosmological polytope are labeled by collections of pairwise non-overlapping tubes, called \emph{acyclic partitions}, satisfying the following conditions
\begin{enumerate}
\item \emph{Support}. If $e=uv \in s_\tau$ then $u,v \in s_\tau$.
\item \emph{Acyclic}. The directed graph $\mathcal{D}_\tau$ whose nodes are the tubes of $\tau$, with an arrow $t\to t'$ for $t\ne t'$ whenever a vertex-node in $t$ is adjacent to an edge-node in $t'$, contains no directed cycles.
\end{enumerate}
Examples failing the support and acyclic conditions for the two-site chain and one-loop bubble are 
\begin{align}
\vcenter{\hbox{\includegraphics[scale=1.2]{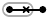}}} \quad \vcenter{\hbox{\includegraphics[scale=1.2]{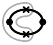}}} \quad \vcenter{\hbox{\includegraphics[scale=1.2]{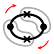}}} \quad \vcenter{\hbox{\includegraphics[scale=1.2]{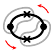}}}.
\end{align}
An acyclic partition with $k$ tubes labels a codimension-$k$ face of the cosmological polytope. The acyclic partitions for the two-site chain and the one-loop bubble are displayed in figures~\ref{fig:two-chain-cosmo} and~\ref{fig:bubble} respectively.

We order acyclic partitions by reverse refinement, writing $\sigma\preceq\tau$ when every tube of $\sigma$ is a union of tubes of $\tau$. This order agrees with face containment in the \emph{dual} cosmological polytope:
\begin{align}
F^\vee_{\sigma}\subseteq F^\vee_{\tau}
\quad\longleftrightarrow\quad
\sigma\preceq\tau,
\end{align}
where $F^\vee_\sigma$ and $F^\vee_\tau$ are the corresponding dual faces. 
\\ \\
\textbf{Letters --- } 
Let $\partial_V t$ and $\partial_E t$ denote the set of links crossing the tube $t$ whose enclosed endpoints are vertex-nodes and edge-nodes, respectively. To each tube of $\tilde G$ we associate the letter 
\begin{equation}
\mathcal{E}_t
=
\sum_{v\in t\cap V}X_v
+\sum_{e \in \partial_V t}Y_e
-\sum_{e \in \partial_E t}Y_e.
\end{equation}
The letters associated with $\tau$ cut out the corresponding face of the cosmological polytope
\begin{align}
F_\tau = \mathcal{P}_G \cap \{ \mathcal{E}_t =0 : t \in \tau \}.
\end{align}
We depict a letter by highlighting its tube; any non-highlighted tubes serve only to specify the surrounding partition, for example

\begin{align}
&\vcenter{\hbox{\includegraphics[scale=1.1]{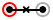}}}=\vcenter{\hbox{\includegraphics[scale=1.1]{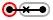}}}=X_1+Y, \qquad \vcenter{\hbox{\includegraphics[scale=1.1]{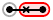}}}=X_2-Y.
\end{align}
When several tubes are highlighted, the diagram denotes the product of their letters
\begin{align}
 &\vcenter{\hbox{\includegraphics[scale=1.1]{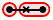}}}=(X_1+Y)(X_2-Y).
\end{align}
Suppose $F^\vee_\sigma$ is a codimension-one face of $F_\tau^\vee$, denoted by $\sigma \preccdot \, \tau$. Then $|\tau|=|\sigma|+1$ and $\sigma$ is obtained from $\tau$ by either: deleting a tube $t_{\rm sink}$ with no outgoing arrows in $\mathcal{D}_\tau$; or merging two tubes along an arrow $t_{\rm tail} \rightarrow t_{\rm head}$ in $\mathcal{D}_\tau$, provided the resulting
collection remains an acyclic partition. To each cover we assign the combination of letters 
\begin{align}
\ell_{\sigma \precdot \tau} = 
\begin{cases}
\mathcal{E}_{t_\text{tail}}/\mathcal{E}_{t_\text{head}} & \text{merge } t_{\text{tail}} \rightarrow t_{\text{head}},\\
\mathcal{E}_{t_{\rm sink}} & \text{delete } t_{\rm sink}.
\end{cases}
\end{align}
An example of each type of cover $\sigma \precdot \,\tau$ is demonstrated by
\begin{align}
\ell_{\vcenter{\hbox{\includegraphics[scale=0.9]{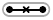}}},\vcenter{\hbox{\includegraphics[scale=0.9]{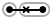}}}} = \frac{\vcenter{\hbox{\includegraphics[scale=1]{figs/tubing_1_e2_red_1.pdf}}}}{\vcenter{\hbox{\includegraphics[scale=1]{figs/tubing_1_e2_red_e2.pdf}}}}, \quad \ell_{ \vcenter{\hbox{\includegraphics[scale=0.9]{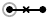}}},\vcenter{\hbox{\includegraphics[scale=0.9]{figs/tubing_1_e2.pdf}}}} = \vcenter{\hbox{\includegraphics[scale=1]{figs/tubing_1_e2_red_e2.pdf}}},
\end{align}
where the first cover is a merger and the second a
deletion.
\\ \\
\textbf{Basis of faces --- } As pointed out in the previous section, a face labels a basis function of the kinematic flow precisely when it contains at least one vertex from every edge triangle and none of the marked twist points. These conditions are equivalent to the following conditions on its acyclic partition: every tube contains a vertex-node and every vertex-node is contained within a tube. We denote the set of such basis partitions by $\mathcal{B}_G$, and the subset containing exactly $k$ tubes by $\mathcal{B}_G^k$.

Only $\tau \in \mathcal{B}_G$ with the same edge support $s_\tau \cap E$ are related by refinement. For each fixed edge support, their poset is dual to the poset of nonempty faces of a graphical zonotope, recovering the sector decomposition of \cite{Baumann:2025qjx,Glew:2025ypb}. The basis of faces highlighted by graphical zonotope sector for the two-site chain and one-loop bubble is
shown in figures~\ref{fig:two-chain-cosmo} and~\ref{fig:bubble}, respectively.

We associate to each $\tau\in\mathcal B_G$ a twisted Laplace
integral over the dual normal cone of $F_\tau$.
On this cone, the site coordinates $\eta_v$ for
$v\in t\cap V$ share a common value, denoted $\eta_t$.
The original edge coordinates are fixed by
\begin{equation}
\eta_e=
\begin{cases}
\eta_u+\eta_v-2\eta_t,
& e=(uv)\in t\in\tau,\\
\eta_u+\eta_v,
& e=(uv)\notin s_\tau.
\end{cases}
\end{equation}
Substituting these relations into the Laplace exponent gives
$\lambda(\mathcal Y)=\sum_{t\in\tau}\eta_t\mathcal E_t$.
We define the corresponding basis function by
\begin{align}
\mathcal{I}_\tau =\int_0^\infty \prod_{t \in \tau}
\frac{d \eta_t \,e^{- \eta_t \mathcal{E}_t}}
{\eta_t^{1 + \alpha_t }}
\prod_{t\rightarrow t'}\Theta(\eta_t - \eta_{t'}),
\end{align}
where $\alpha_t=\sum_{v\in t\cap V}\alpha_v$.
The product contains one step function for each distinct
arrow of $\mathcal D_\tau$, imposing the cone inequalities
$\eta_t\geq\eta_{t'}$.

The normalised wavefunction is expressed in this basis as the alternating sum
\begin{align}
\tilde{\Psi}_G^{(\boldsymbol\alpha)}
&=
\sum_{\tau\in \mathcal{B}_G^n}
(-1)^{|E\setminus s_\tau|} \, \mathcal{I}_\tau,
\end{align}
where the sum is over all basis partitions containing $n$ tubes.
\\ \\
{\bf Differential equations --- }
The differential equations follow from the twisted Laplace representation by the same integration-by-parts argument used in the two-site example. Differentiating with respect to a letter $\mathcal E_t$ brings down $-\eta_t$ from the exponential. Integrating by parts as in \eqref{eq:face-euler} produces the diagonal term $\alpha_t\mathcal I_\tau\,\dlog\mathcal E_t$, together with integrals over the boundaries of the dual normal cone.

At a merger boundary $\eta_{t_{\rm tail}}=\eta_{t_{\rm head}}$ corresponding to a cover $\sigma\precccdot \, \tau$, the two letters and twists add, and the boundary integral is precisely $\mathcal I_\sigma$. This boundary is a lower limit for $\eta_{t_{\rm tail}}$ and an upper limit for $\eta_{t_{\rm head}}$, giving the coefficient $\dlog\mathcal E_{t_{\rm head}}-\dlog\mathcal E_{t_{\rm tail}}=-\dlog\ell_{\sigma,\tau}$. Deletion boundaries at $\eta_{t_{\rm sink}}=0$ make no contribution in our convergence region. We therefore recover the differential equations of~\cite{Baumann:2025qjx} directly from the geometry of the cosmological polytope
\begin{align}
{\rm d}\mathcal{I}_\tau = \mathcal{I}_\tau\left(\sum_{t \in \tau} \alpha_t \dlog\mathcal{E}_t \right)  - \sum_{\substack{\sigma \precdot \tau \\ {\rm merge}}} \mathcal{I}_\sigma \dlog \ell_{\sigma ,\tau}.
\end{align}
Since mergers preserve the edge support, the flow separates into graphical zonotope sectors~\cite{Baumann:2025qjx,Glew:2025ypb}.
The cosmological polytope organizes these sectors within a single geometry.

The differential equations for the two-site chain are given by 
\begin{align}
\operatorname{d}\! \mathcal{I}_{\vcenter{\hbox{\includegraphics[scale=0.9]{figs/tubing_1_e2.pdf}}}} =& \left( \alpha_1 \dlog \! \vcenter{\hbox{\includegraphics[scale=0.9]{figs/tubing_1_e2_red_1.pdf}}} + \alpha_2  \dlog \! \vcenter{\hbox{\includegraphics[scale=0.9]{figs/tubing_1_e2_red_e2.pdf}}}  \right) \mathcal{I}_{\vcenter{\hbox{\includegraphics[scale=0.9]{figs/tubing_1_e2.pdf}}}} \notag \\[2pt]
-& \left( \dlog \! \vcenter{\hbox{\includegraphics[scale=1]{figs/tubing_1_e2_red_1.pdf}}}  - \dlog \!\vcenter{\hbox{\includegraphics[scale=0.9]{figs/tubing_1_e2_red_e2.pdf}}}   \right) \mathcal{I}_{\vcenter{\hbox{\includegraphics[scale=0.9]{figs/tubing_1e2.pdf}}}}, \notag  \\[4pt]
\operatorname{d}\! \mathcal{I}_{\vcenter{\hbox{\includegraphics[scale=0.9]{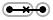}}}} =& \left( \alpha_1 \dlog \! \vcenter{\hbox{\includegraphics[scale=0.9]{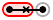}}} + \alpha_2  \dlog \! \vcenter{\hbox{\includegraphics[scale=0.9]{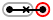}}}  \right) \mathcal{I}_{\vcenter{\hbox{\includegraphics[scale=0.9]{figs/tubing_1e_2.pdf}}}} \notag \\[2pt]
-& \left( \dlog \! \vcenter{\hbox{\includegraphics[scale=0.9]{figs/tubing_1e_2_red_2.pdf}}}  - \dlog \!\vcenter{\hbox{\includegraphics[scale=0.9]{figs/tubing_1e_2_red_1e.pdf}}}   \right)\mathcal{I}_{\vcenter{\hbox{\includegraphics[scale=0.9]{figs/tubing_1e2.pdf}}}}, \notag  \\[4pt]
\operatorname{d}\! \mathcal{I}_{\vcenter{\hbox{\includegraphics[scale=0.9]{figs/tubing_1e2.pdf}}}} =& \left( \alpha_1 + \alpha_2 \right) \dlog \! \vcenter{\hbox{\includegraphics[scale=0.9]{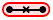}}} \, \mathcal{I}_{\vcenter{\hbox{\includegraphics[scale=0.9]{figs/tubing_1e2.pdf}}}}.
\end{align}
The remaining sector consists of a single basis element with differential
\begin{align}
\operatorname{d}\! \mathcal{I}_{\vcenter{\hbox{\includegraphics[scale=0.9]{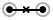}}}} =& \left( \alpha_1 \dlog \! \vcenter{\hbox{\includegraphics[scale=0.9]{figs/tubing_1_2_red_1.pdf}}}  + \alpha_2 \dlog \! \vcenter{\hbox{\includegraphics[scale=0.9]{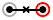}}}  \right) \mathcal{I}_{\vcenter{\hbox{\includegraphics[scale=0.9]{figs/tubing_1_2.pdf}}}}.
\end{align}
These are the two-site equations \eqref{eq:full-system}, expressed in the
partition notation.

\section{Symbology}
Setting $\alpha_v=\epsilon$ at every vertex, we expand the wavefunction around $\epsilon=0$, whose leading term is the de Sitter
wavefunction. To organize this expansion, we first bring the differential
equations into $\epsilon$-factorized form by rescaling the basis functions as
\begin{align}
\mathcal{J}_\tau = (-\epsilon)^{|\tau|}\mathcal{I}_\tau, \qquad \mathcal{J}_\tau=\sum_{r \geq0} \epsilon^r \mathcal{J}_{\tau}^{(r)}.
\end{align}
Writing $v_t=|t\cap V|$ and $h_{\tau}= \prod_{t \in \tau} \mathcal{E}_t^{v_t}$, the rescaled flow is
\begin{align}
\mathrm d\mathcal J_\tau=\epsilon\bigg[&
\mathcal J_\tau\,\dlog \, h_{\tau}+\sum_{\substack{\sigma\precdot\tau\\\mathrm{merge}}}
\mathcal J_\sigma\,\mathrm d\log\ell_{\sigma,\tau}
\bigg].
\label{eq:sym-epsilon-flow}
\end{align}
Rather than solve for the full functions, we can instead study their \emph{symbols}, which record the ordered logarithmic integration kernels:  if $\mathrm dF=\sum_iF_i\,\mathrm d\log f_i$, then $\mathcal S(F)=\sum_i\mathcal S(F_i)\otimes f_i$. Each tensor slot obeys the usual logarithmic identities. For $r>0$, $\mathcal S(\mathcal J_\tau^{(r)})$ denotes the length-$r$ symbol. This gives the symbol recursion
{
\begin{align}
\mathcal{S}(\mathcal{J}_\tau^{(r+1)}) = \mathcal{S}(\mathcal{J}_\tau^{(r)}) \otimes & \,h_{\tau} +\sum_{\substack{\sigma \precdot \tau \\ {\rm merge}}} \mathcal{S}(\mathcal{J}_\sigma^{(r)}) \otimes \ell_{\sigma,\tau}.
 \label{eq:sym}
\end{align}
}
The initial conditions for the symbol recursion are the finite limits of the rescaled periods as $\epsilon\to0$, given explicitly by
{\small
\begin{align}
\mathcal{S}(\mathcal{J}^{(0)}_\tau)=c_\tau=
\sum_{\pi\in\mathrm{LE}(\mathcal D_\tau)}
\prod_{j=1}^{|\tau|}
\frac{1}{\sum_{i=j}^{|\tau|}v_{t_{\pi(i)}}},
\qquad c_\varnothing=1.
\label{eq:lin}
\end{align}
}
Here the sum is over all linear extensions: orderings of the tubes that place the tail of every arrow before its head. For example, the following partition has two linear extensions:
\begin{align}
\tau= \vcenter{\hbox{\includegraphics[scale=0.9]{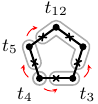}}}. \qquad \begin{matrix}
(t_4 , t_3 , t_5 , t_{12}), \\[0.2cm]
(t_4 , t_5 , t_3 , t_{12}).
\end{matrix}
\end{align}
The tube weights for either extension are $(1, 1, 1, 2)$, with corresponding suffix sums $(5, 4, 3, 2)$, which gives
\begin{align}
c_\tau =\frac{1}{5 \cdot 4 \cdot 3 \cdot 2}+\frac{1}{5 \cdot 4 \cdot 3 \cdot 2}=\frac{1}{60}.
\end{align}
The recursion \eqref{eq:sym} has a closed form solution as a sum over flags of faces of the dual cosmological polytope as we now describe.
\\ \\ 
\textbf{Flags of faces --- }Consider a face labelled by an acyclic partition $\tau$ with $k$ tubes. Its corresponding face has dimension $k-1$ in the dual. A saturated flag
$\mathcal F:\varnothing\to\tau$ is a sequence
\begin{align}
\varnothing=\tau_0\preccdot \, \tau_1\preccdot \, \cdots  
\preccdot \, \tau_k=\tau, \qquad |\tau_{i+1}|= |\tau_{i}|+1,
\label{eq:sym-strict-flag}
\end{align}
where both merger and deletion covers are included. To each flag we associate the weight-$(k+r)$ tensor word sum
{\small
\begin{align}
\omega^{(r)}_\mathcal{F} = \sum_{r_1+\ldots +r_k =r}\ell_{\varnothing , \tau_1} \otimes h_{\tau_1}^{\otimes {r_1}} \otimes \ldots  \otimes \ell_{\tau_{k-1}, \tau} \otimes h_{\tau}^{\otimes {r_k}}.
\end{align}
}
Here $r_i$ are non-negative integers which represent \emph{holds} in the flag, where no step up the face poset is made. Tensor power zero denotes the empty word.

To each dual face labeled by an acyclic partition $\tau$ we associate the sum over flags
 \begin{align}
w_\tau^{(r)}
=
\sum_{\mathcal F:\varnothing\to\tau}\omega_{\mathcal F}^{(r)}.
\label{eq:sym-face-word}
\end{align}
We set $w_\tau^{(r)}=0$
for $r<0$, $w_\varnothing^{(0)}=1$, and
$w_\varnothing^{(r)}=0$ for $r>0$.

We propose the following closed form solution to the recursion \eqref{eq:sym}
\begin{align}
\mathcal S(\mathcal J_\tau^{(r)})
=
\sum_{\substack{\sigma\preceq\tau\\\sigma\subseteq\tau}}
c_{\tau\setminus\sigma}\,
w_\sigma^{(r-|\sigma|)}.
\label{eq:sym-sector-solution}
\end{align}
The sum runs over all acyclic partitions $\sigma\preceq\tau$ that are also subsets of
$\tau$ as collections of tubes, including $\varnothing$ and
$\tau$. The coefficient $c_{\tau \setminus \sigma}$ is computed by \eqref{eq:lin} applied to $\mathcal{D}_\tau$ with vertices corresponding to tubes of $\sigma$ removed. The complement need not label a face of the cosmological polytope. The exponent counts holds, so every summand has weight $r$. 

To see how this satisfies the recursion, consider \eqref{eq:sym-sector-solution} for $r \geq 1$ in the two-site example
\begin{align}
\mathcal S\!\left(
\mathcal J_{\vcenter{\hbox{\includegraphics[scale=0.9]{figs/tubing_1_e2.pdf}}}}^{(r+1)}
\right)
= 
w_{\vcenter{\hbox{\includegraphics[scale=0.9]{figs/tubing_1_e2.pdf}}}}^{(r-1)}+w_{\vcenter{\hbox{\includegraphics[scale=0.9]{figs/tubing_1.pdf}}}}^{(r)}
\end{align}
Since the last slot of each tensor word corresponds to a hold, a merger, or a deletion, we can write the first term as
{\small
\begin{align}
w_{\vcenter{\hbox{\includegraphics[scale=0.9]{figs/tubing_1_e2.pdf}}}}^{(r-2)} \otimes \vcenter{\hbox{\includegraphics[scale=0.9]{figs/tubing_1_e2_red.pdf}}}+w_{\vcenter{\hbox{\includegraphics[scale=0.9]{figs/tubing_1e2.pdf}}}}^{(r-1)} \otimes \frac{\vcenter{\hbox{\includegraphics[scale=0.9]{figs/tubing_1_e2_red_1.pdf}}}}{\vcenter{\hbox{\includegraphics[scale=0.9]{figs/tubing_1_e2_red_e2.pdf}}}}+w_{\vcenter{\hbox{\includegraphics[scale=0.9]{figs/tubing_1.pdf}}}}^{(r-1)} \otimes \vcenter{\hbox{\includegraphics[scale=0.9]{figs/tubing_1_e2_red_e2.pdf}}}.
\end{align}
}
The second term must end with a hold and therefore satisfies
\begin{align}
w_{\vcenter{\hbox{\includegraphics[scale=0.9]{figs/tubing_1.pdf}}}}^{(r)}=w_{\vcenter{\hbox{\includegraphics[scale=0.9]{figs/tubing_1.pdf}}}}^{(r-1)} \otimes \vcenter{\hbox{\includegraphics[scale=0.9]{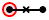}}}
\end{align}
Substituting these expressions and combining the final
letters of the terms with the same one-tube prefix gives
\begin{align}
\mathcal S\!\left(
\mathcal J_{\vcenter{\hbox{\includegraphics[scale=0.9]{figs/tubing_1_e2.pdf}}}}^{(r+1)}
\right)
= \bigg(w_{\vcenter{\hbox{\includegraphics[scale=0.9]{figs/tubing_1_e2.pdf}}}}^{(r-2)}+ &w_{\vcenter{\hbox{\includegraphics[scale=0.9]{figs/tubing_1.pdf}}}}^{(r-1)} \bigg)\otimes \vcenter{\hbox{\includegraphics[scale=0.9]{figs/tubing_1_e2_red.pdf}}} \notag \\
& \qquad +w_{\vcenter{\hbox{\includegraphics[scale=0.9]{figs/tubing_1e2.pdf}}}}^{(r-1)} \otimes \frac{\vcenter{\hbox{\includegraphics[scale=0.9]{figs/tubing_1_e2_red_1.pdf}}}}{\vcenter{\hbox{\includegraphics[scale=0.9]{figs/tubing_1_e2_red_e2.pdf}}}}.
\end{align}
Recognizing the bracket and the merged word as the
order-$r$ symbols of the original and merged basis functions, respectively, we recover \eqref{eq:sym}. 

We have checked this solution against the symbol recursion through weight four for the two-site
chain and bubble, and through weight five for the
three-site chain.
\\ \\ 
{ \bf Wavefunction symbol --- }Expanding the normalised wavefunction as 
\begin{align}
\tilde{\Psi}_G^{(\epsilon,\ldots,\epsilon)} = \sum_{r \geq 0} \epsilon^r\, \tilde\Psi_G^{(r)},
\end{align}
the weight-$(n+r)$ symbol at order $\epsilon^r$ is given by
\begin{align}
\mathcal S(\tilde\Psi_G^{(r)})
=
\sum_{\tau\in \mathcal{B}_G^n}
(-1)^{n+|\bar{s}_\tau|}
\mathcal S(\mathcal J_\tau^{(n+r)}),
\quad r\geq0.
\label{eq:sym-wavefunction-symbol}
\end{align}
As a consistency check, one can verify that all negative powers of \(\epsilon\) cancel in the wavefunction sum, leaving the normalized de Sitter wavefunction at leading order.

Remarkably, the $\sigma \subsetneq \tau$ contributions
from \eqref{eq:sym-sector-solution} cancel in the sum, leaving only
the $\sigma = \tau$ terms
\begin{align}
\mathcal S(\tilde\Psi_G^{(r)})
&=
\sum_{\tau\in \mathcal{B}_G^n}(-1)^{ n+|\bar{s}_\tau|} \, w_\tau^{(r)}.
\label{eq:sym-physical-symbol}
\end{align}
This expresses the wavefunction symbol as a sum over flags of faces of the dual cosmological polytope, with the same finite collection of flags determining every order in the \(\epsilon\) expansion!
\\ \\
{\bf Two-site chain --- }Applying these definitions to the two-site chain, the wavefunction 
symbol is
\begin{align}
\mathcal S(\tilde \Psi_2^{(r)})={}&
w_{\vcenter{\hbox{\includegraphics[scale=0.9]{figs/tubing_1_e2.pdf}}}}^{(r)}
+w_{\vcenter{\hbox{\includegraphics[scale=0.9]{figs/tubing_1e_2.pdf}}}}^{(r)}-w_{\vcenter{\hbox{\includegraphics[scale=0.9]{figs/tubing_1_2.pdf}}}}^{(r)}.
\label{eq:sym-two-site-combination}
\end{align}
Each term is a sum over two flags, given by
\begin{align}
w_{\vcenter{\hbox{\includegraphics[scale=0.85]{figs/tubing_1_e2.pdf}}}}^{(r)}
={}&
\omega_{\vcenter{\hbox{\includegraphics[scale=0.85]{figs/tubing_empty.pdf}}} \precdot \vcenter{\hbox{\includegraphics[scale=0.85]{figs/tubing_1e2.pdf}}}
\precdot
\vcenter{\hbox{\includegraphics[scale=0.85]{figs/tubing_1_e2.pdf}}}}^{(r)}+\omega_{\vcenter{\hbox{\includegraphics[scale=0.85]{figs/tubing_empty.pdf}}} \precdot\vcenter{\hbox{\includegraphics[scale=0.85]{figs/tubing_1.pdf}}}
\precdot
\vcenter{\hbox{\includegraphics[scale=0.85]{figs/tubing_1_e2.pdf}}}}^{(r)}, \notag \\
w_{\vcenter{\hbox{\includegraphics[scale=0.85]{figs/tubing_1e_2.pdf}}}}^{(r)}
={}&
\omega_{\vcenter{\hbox{\includegraphics[scale=0.85]{figs/tubing_empty.pdf}}} \precdot \vcenter{\hbox{\includegraphics[scale=0.85]{figs/tubing_1e2.pdf}}}
\precdot
\vcenter{\hbox{\includegraphics[scale=0.85]{figs/tubing_1e_2.pdf}}}}^{(r)}+\omega_{\vcenter{\hbox{\includegraphics[scale=0.85]{figs/tubing_empty.pdf}}} \precdot\vcenter{\hbox{\includegraphics[scale=0.85]{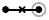}}}
\precdot
\vcenter{\hbox{\includegraphics[scale=0.85]{figs/tubing_1e_2.pdf}}}}^{(r)}, \notag \\
w_{\vcenter{\hbox{\includegraphics[scale=0.85]{figs/tubing_1_2.pdf}}}}^{(r)}
={}&
\omega_{\vcenter{\hbox{\includegraphics[scale=0.85]{figs/tubing_empty.pdf}}} \precdot \vcenter{\hbox{\includegraphics[scale=0.85]{figs/tubing_1.pdf}}}
\precdot
\vcenter{\hbox{\includegraphics[scale=0.85]{figs/tubing_1_2.pdf}}}}^{(r)}+\omega_{\vcenter{\hbox{\includegraphics[scale=0.85]{figs/tubing_empty.pdf}}} \precdot\vcenter{\hbox{\includegraphics[scale=0.85]{figs/tubing_2.pdf}}}
\precdot
\vcenter{\hbox{\includegraphics[scale=0.85]{figs/tubing_1_2.pdf}}}}^{(r)}. \notag
\end{align}
Written out explicitly, this becomes
\begin{align}
w^{(r)}_{\vcenter{\hbox{\includegraphics[scale=0.9]{figs/tubing_1_e2.pdf}}}} = \sum_{j=0}^r  \bigg[ 2^{j} &\vcenter{\hbox{\includegraphics[scale=0.9]{figs/tubing_1e2_red.pdf}}} \otimes \vcenter{\hbox{\includegraphics[scale=0.9]{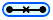}}}^{\otimes j} \otimes \frac{\vcenter{\hbox{\includegraphics[scale=0.9]{figs/tubing_1_e2_red_1.pdf}}}}{\vcenter{\hbox{\includegraphics[scale=0.9]{figs/tubing_1_e2_red_e2.pdf}}}} \otimes \vcenter{\hbox{\includegraphics[scale=0.9]{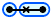}}}^{\otimes (r-j)} \notag \\
+ &\vcenter{\hbox{\includegraphics[scale=0.9]{figs/tubing_1_red.pdf}}} \otimes \vcenter{\hbox{\includegraphics[scale=0.9]{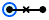}}}^{\otimes j} \otimes \vcenter{\hbox{\includegraphics[scale=0.9]{figs/tubing_1_e2_red_e2.pdf}}} \otimes \vcenter{\hbox{\includegraphics[scale=0.9]{figs/tubing_1_e2_blue.pdf}}}^{\otimes (r-j)} \bigg], \notag \\
w^{(r)}_{\vcenter{\hbox{\includegraphics[scale=0.9]{figs/tubing_1e_2.pdf}}}} = \sum_{j=0}^r  \bigg[ 2^{j}&  \vcenter{\hbox{\includegraphics[scale=0.9]{figs/tubing_1e2_red.pdf}}} \otimes \vcenter{\hbox{\includegraphics[scale=0.9]{figs/tubing_1e2_blue.pdf}}}^{\otimes j} \otimes \frac{\vcenter{\hbox{\includegraphics[scale=0.9]{figs/tubing_1e_2_red_2.pdf}}}}{\vcenter{\hbox{\includegraphics[scale=0.9]{figs/tubing_1e_2_red_1e.pdf}}}} \otimes \vcenter{\hbox{\includegraphics[scale=0.9]{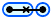}}}^{\otimes (r-j)}  \notag \\
+  &\vcenter{\hbox{\includegraphics[scale=0.9]{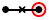}}} \otimes \vcenter{\hbox{\includegraphics[scale=0.9]{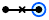}}}^{\otimes j} \otimes \vcenter{\hbox{\includegraphics[scale=0.9]{figs/tubing_1e_2_red_1e.pdf}}} \otimes \vcenter{\hbox{\includegraphics[scale=0.9]{figs/tubing_1e_2_blue.pdf}}}^{\otimes (r-j)}\bigg], \notag \\
w^{(r)}_{\vcenter{\hbox{\includegraphics[scale=0.9]{figs/tubing_1_2.pdf}}}} = \sum_{j=0}^r  \bigg[ &\vcenter{\hbox{\includegraphics[scale=0.9]{figs/tubing_1_red.pdf}}} \otimes \vcenter{\hbox{\includegraphics[scale=0.9]{figs/tubing_1_blue.pdf}}}^{\otimes j} \otimes \vcenter{\hbox{\includegraphics[scale=0.9]{figs/tubing_1_2_red_2.pdf}}} \otimes \vcenter{\hbox{\includegraphics[scale=0.9]{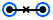}}}^{\otimes (r-j)}\notag \\
+  &\vcenter{\hbox{\includegraphics[scale=0.9]{figs/tubing_2_red.pdf}}} \otimes \vcenter{\hbox{\includegraphics[scale=0.9]{figs/tubing_2_blue.pdf}}}^{\otimes j} \otimes \vcenter{\hbox{\includegraphics[scale=0.9]{figs/tubing_1_2_red_1.pdf}}} \otimes \vcenter{\hbox{\includegraphics[scale=0.9]{figs/tubing_1_2_blue.pdf}}}^{\otimes (r-j)}  \bigg]. \notag 
\end{align}
Here blue highlighting marks the hold slots without changing the letters represented by the diagrams. Omitting the hold slots leaves the sequence of cover letters associated with the underlying saturated flag. At $r=0$, this reduces to the de Sitter symbol of \cite{Hillman:2019wgh}. At $r=1$, our formula reproduces, up to an overall minus sign, the first subleading symbol of \cite{Fu:2026dqb}. It would be interesting to relate our flag formula to the cluster-algebra structure recently observed in wavefunction symbols \cite{Ferro:2026rrf,Ferro:2026oph,Paranjape:2026htn,Capuano:2025myy,Capuano:2026pgq,Glazer:2026whh}.

\section{Conclusion}
We have shown how the rules of kinematic flow---the differential equations governing the cosmological wavefunction for conformally coupled scalars in power-law FRW cosmologies---are encoded directly in the boundary structure of the cosmological polytope. This polytope is the convex hull of edge triangles. In each triangle, the two edge midpoints corresponding to the endpoint vertices of the graph edge are marked as twist points. The basis functions correspond to faces that avoid these twist points and contain at least one vertex from every triangle. Once these faces are identified, their differential equations are read directly from the dual boundary structure: we simply flow down the dual cosmological polytope.

We also proposed a closed combinatorial formula for the wavefunction symbol in terms of flags of faces of the dual cosmological polytope to all orders in the $\epsilon$ expansion around the de Sitter limit.

These results demonstrate the power of the positive geometry philosophy beyond the integrand: the same cosmological polytope controls the rational integrand, the differential equations and therefore the symbol of the integrated wavefunction!

Our results suggest several natural directions. Recent work has studied the full coaction of cosmological wavefunction coefficients, which retains information about lower-weight functions and transcendental constants that their symbols discard \cite{McLeod:2026kpo,McLeod:2026jpz,Fu:2026dqb}. It would be interesting to explain the proposed diagrammatic rules for this coaction directly from the cosmological polytope. It would be interesting to extend these results to more physically relevant cases, such as general masses. The immediate difficulty in this extension is that we do not know the geometry that encodes the integrand of massive cosmological correlators/wavefunctions. On the other hand, the differential equations for massive states studied in \cite{Baumann:2026atn} share many features with the conformally coupled case considered here. Investigating their structure may reveal a similar geometric description. 

The Born rule expresses the correlator as a sum over
cuts of the wavefunction graph. The correlator uses the same face
periods as the wavefunction, with different coefficients, including
for loop graphs at fixed loop momenta. In \cite{GeometryCosmoCorr}, the authors provide a geometry of the correlator, it would be interesting  to understand how their boundary structure determines the kinematic flow. Additionally, it would also be interesting to 
find a compact sum over flags for the symbols of conformally coupled
$\phi^3$ correlators in de Sitter and use it to explain the reduced
alphabet observed in \cite{Chowdhury:2026dwm}.

\section*{Acknowledgements}
We thank Nima Arkani-Hamed, Carolina Figueiredo and Stefan Forcey for discussions on related topics. We thank Andrzej Pokraka, Andrew McLeod and Lecheng Ren for coordinating submissions. RG and FV are supported by the Institute for Advanced Study and an anonymous donor.

\onecolumngrid  

\appendix

\setcounter{secnumdepth}{1}

\section{The three-site chain}
\setlength{\abovedisplayskip}{4pt plus 2pt minus 1pt}
\setlength{\belowdisplayskip}{4pt plus 2pt minus 1pt}
\setlength{\abovedisplayshortskip}{2pt plus 1pt}
\setlength{\belowdisplayshortskip}{2pt plus 1pt}
\setlength{\intextsep}{6pt plus 2pt minus 2pt}
For the chain $1-2-3$, write the vertices of the $12$ and $23$ triangles as $\mathbf{p}_i$ and $\mathbf{q}_i$:
\begin{equation}
 \begin{aligned}
 \mathbf{p}_0&=\mathbf{x}_1+\mathbf{x}_2-\mathbf{y}_{12},
 &\qquad \mathbf{p}_1&=\mathbf{x}_1-\mathbf{x}_2+\mathbf{y}_{12},
 &\qquad \mathbf{p}_2&=-\mathbf{x}_1+\mathbf{x}_2+\mathbf{y}_{12},\\
 \mathbf{q}_0&=\mathbf{x}_2+\mathbf{x}_3-\mathbf{y}_{23},
 &\qquad \mathbf{q}_1&=\mathbf{x}_2-\mathbf{x}_3+\mathbf{y}_{23},
 &\qquad \mathbf{q}_2&=-\mathbf{x}_2+\mathbf{x}_3+\mathbf{y}_{23}.
 \end{aligned}
 \label{eq:p3-vertex-labels}
\end{equation}
Positivity on these vertices gives $\eta_i\geq0$ and
\begin{equation}
 |\eta_i-\eta_j|\leq\eta_{ij}\leq\eta_i+\eta_j,
 \qquad ij=12,23.
 \label{eq:p3-full-cone}
\end{equation}
After stripping the Gamma functions in Eq.~\eqref{eq:twisted-laplace}, the integrand obeys $\partial_{\eta_{ij}}\widetilde{\mathcal I}_{3\text{-site}}=-Y_{ij}\widetilde{\mathcal I}_{3\text{-site}}$. The twist is independent of the edge coordinates, so integrating out both edge coordinates gives:
\begin{equation}
 \mathcal I_{3\text{-site}}^{(\alpha_1,\alpha_2,\alpha_3)}
 =\frac14\int_{C_G^\vee}
\frac{\mathrm{d}^5\eta\,e^{-\lambda(\mathcal{Y})}}
 {\eta_1^{1+\alpha_1}\eta_2^{1+\alpha_2}\eta_3^{1+\alpha_3}}
 =\frac{1}{4Y_{12}Y_{23}}
 \sum_{\sigma,\rho\in\{0,+,-\}}
 \varepsilon_\sigma\varepsilon_\rho \psi_{\sigma\rho}.
 \label{eq:p3-physical}
\end{equation}
Here $\varepsilon_0=-1$, $\varepsilon_\pm=1$, and $\psi_{\sigma\rho}$ labels an endpoint pair: $0,+,-$ correspond to vertex indices $0,2,1$ in each triangle.
The nine starting faces each fix both edge coordinates: adjoining the twist points spans the entire vector space, $\mathbb R^5$. Choosing only $\mathbf{p}_2$ leaves $\eta_{23}$ free and requires another edge-coordinate total derivative.

For example, $E=[\mathbf{p}_2,\mathbf{q}_2]$ sets $\eta_{12}=\eta_1-\eta_2$ and $\eta_{23}=\eta_2-\eta_3$.
The remaining inequalities give $\eta_1\geq\eta_2\geq\eta_3\geq0$, and restricting the exponent to the dual normal cone of $E$ gives the letters:
\begin{equation}
 \ell_1=X_1+Y_{12},\qquad
 \ell_2=X_2-Y_{12}+Y_{23},\qquad
 \ell_3=X_3-Y_{23},\qquad
 \lambda(\mathcal{Y})=\eta_1\ell_1+\eta_2\ell_2+\eta_3\ell_3.
 \label{eq:p3-example-letters}
\end{equation}
Geometrically, $\ell_i=0$ is the hyperplane through the face $E$ and the other two twist points, $\mathbf{x}_{j}$, with $j\neq i$;
for instance, $\ell_2$ vanishes on $\mathbf{p}_2,\mathbf{q}_2,\mathbf{x}_1,\mathbf{x}_3$.
The three independent site coordinates give three letters and the function
\begin{equation}
 \psi_{++}=\int_{\eta_1>\eta_2>\eta_3>0}
 \prod_{i=1}^3\frac{\mathrm{d}\eta_i}{\eta_i^{1+\alpha_i}}
 e^{-\sum_i\eta_i\ell_i}.
 \label{eq:p3-example-integral}
\end{equation}
For its integrand $\widetilde{\psi}_{++}$, the identity
$\ell_i\partial_{X_i}\widetilde{\psi}_{++}=\alpha_i\widetilde{\psi}_{++}+\partial_{\eta_i}(\eta_i\widetilde{\psi}_{++})$
gives the diagonal term and the boundary flux, which could generate a new function (a boundary face in the dual).
The boundaries $\eta_1=\eta_2$ and $\eta_2=\eta_3$ give the containing triangles
$[\mathbf{p}_1,\mathbf{p}_2,\mathbf{q}_2]$ and $[\mathbf{p}_2,\mathbf{q}_1,\mathbf{q}_2]$, with functions $g_{12}$ and $g_{23}$. By contrast, $\eta_3=0$ gives $[\mathbf{p}_2,\mathbf{q}_2,\mathbf{q}_0]$, containing $\mathbf{x}_3=(\mathbf{q}_0+\mathbf{q}_2)/2$:
its Euler flux vanishes in our convergence region.

With $\alpha_B=\sum_{i\in B}\alpha_i$, $\ell_B=\sum_{i\in B}\ell_i$ and $L_B=\mathrm{d}\log \ell_B$, the kinematic derivative gives
\begin{align}
 \mathrm{d}\psi_{++}={}&(\alpha_1L_1+\alpha_2L_2+\alpha_3L_3)\psi_{++}
 +(L_2-L_1)g_{12}+(L_3-L_2)g_{23},\notag\\
 \mathrm{d}g_{12}={}&(\alpha_{12}L_{12}+\alpha_3L_3)g_{12}
 +(L_3-L_{12})g_{123},\notag\\
 \mathrm{d}g_{23}={}&(\alpha_1L_1+\alpha_{23}L_{23})g_{23}
 +(L_{23}-L_1)g_{123},\notag\\
 \mathrm{d}g_{123}={}&\alpha_{123}L_{123}g_{123}.
 \label{eq:p3-example-system}
\end{align}
For example, $\eta_1=\eta_2$ is a lower limit for $\eta_1$ and an upper limit for $\eta_2$, giving $(L_2-L_1)g_{12}$.
The two parent hyperplanes $\ell_1=0$ and $\ell_2=0$ no longer contain the enlarged face, but $\ell_1+\ell_2=0$ does.
Both triangles reach the scattering tetrahedron $T=[\mathbf{p}_1,\mathbf{p}_2,\mathbf{q}_1,\mathbf{q}_2]$, where all site coordinates coincide and both edge coordinates vanish:
\begin{equation}
 g_{123}=\int_0^\infty\mathrm{d}\eta\,
 \eta^{-1-\alpha_{123}}e^{-\eta(X_1+X_2+X_3)}.
 \label{eq:p3-contact}
\end{equation}
Its projective dual is a vertex, so no further function is generated.

\begin{figure}[!h]
\centering
\begin{tikzpicture}[x=1cm,y=1cm,line join=round,font=\small]
 \begin{scope}
  \coordinate (ap) at (0,0);
  \coordinate (am) at (2.7,0);
  \coordinate (bp) at (0.85,1.7);
  \coordinate (bm) at (1.6,0.6);
  \fill[blue!8] (ap)--(am)--(bp)--cycle;
  \fill[blue!12] (ap)--(am)--(bm)--cycle;
  \draw[gray,densely dashed] (ap)--(am) (bp)--(bm);
  \draw[blue!70!black,thick] (ap)--(bp)--(am)--(bm)--cycle;
  \fill[gray] (ap) circle (1.3pt) (am) circle (1.3pt)
   (bp) circle (1.3pt) (bm) circle (1.3pt);
  \node[below left] at (ap) {$\mathbf{p}_2$};
  \node[below right] at (am) {$\mathbf{p}_1$};
  \node[above] at (bp) {$\mathbf{q}_2$};
  \node[right] at (bm) {$\mathbf{q}_1$};
  \node at (1.35,2.4) {Scattering tetrahedron $T$};
  \node[font=\scriptsize,align=center] at (1.35,-0.8)
   {$4$ edges $+\ 4$ triangles $+\ 1$ tetrahedron\\$9$ functions};
 \end{scope}
 \begin{scope}[xshift=4.7cm]
  \coordinate (a0) at (0,0);
  \coordinate (bp) at (2.3,0);
  \coordinate (bm) at (1.15,1.7);
  \fill[blue!10] (a0)--(bp)--(bm)--cycle;
  \draw[blue!70!black,thick] (bp)--(a0)--(bm);
  \draw[gray,densely dashed] (bp)--(bm);
  \fill[gray] (a0) circle (1.3pt) (bp) circle (1.3pt) (bm) circle (1.3pt);
  \node[below left] at (a0) {$\mathbf{p}_0$};
  \node[below right] at (bp) {$\mathbf{q}_2$};
  \node[above] at (bm) {$\mathbf{q}_1$};
  \node at (1.15,2.4) {$[\mathbf{p}_0,\mathbf{q}_1,\mathbf{q}_2]$};
  \node[font=\scriptsize,align=center] at (1.15,-0.8)
   {$2$ edges $+\ 1$ triangle\\$3$ functions};
 \end{scope}
 \begin{scope}[xshift=8.8cm]
  \coordinate (b0) at (0,0);
  \coordinate (ap) at (2.3,0);
  \coordinate (am) at (1.15,1.7);
  \fill[blue!10] (b0)--(ap)--(am)--cycle;
  \draw[blue!70!black,thick] (ap)--(b0)--(am);
  \draw[gray,densely dashed] (ap)--(am);
  \fill[gray] (b0) circle (1.3pt) (ap) circle (1.3pt) (am) circle (1.3pt);
  \node[below left] at (b0) {$\mathbf{q}_0$};
  \node[below right] at (ap) {$\mathbf{p}_2$};
  \node[above] at (am) {$\mathbf{p}_1$};
  \node at (1.15,2.4) {$[\mathbf{p}_1,\mathbf{p}_2,\mathbf{q}_0]$};
  \node[font=\scriptsize,align=center] at (1.15,-0.8)
   {$2$ edges $+\ 1$ triangle\\$3$ functions};
 \end{scope}
 \begin{scope}[xshift=13cm]
  \draw[blue!70!black,thick] (0,0.6)--(2.1,0.6);
  \fill[gray] (0,0.6) circle (1.3pt) (2.1,0.6) circle (1.3pt);
  \node[below] at (0,0.6) {$\mathbf{p}_0$};
  \node[below] at (2.1,0.6) {$\mathbf{q}_0$};
  \node at (1.05,2.4) {$[\mathbf{p}_0,\mathbf{q}_0]$};
  \node[font=\scriptsize,align=center] at (1.05,-0.8)
   {$1$ edge\\$1$ function};
 \end{scope}
\end{tikzpicture}
\end{figure}
The 16 admissible faces form the $9+3+3+1$ sectors shown above: blue edges and filled faces are selected.
Grey vertices and dashed edges miss one $\mathbf{y}_{ij}$ direction even after adjoining the twist points.
Every selected edge couples to its containing selected triangles, which couple to $T$ when present; $[\mathbf{p}_0,\mathbf{q}_0]$ has no surviving descendant.
Off-diagonal entries thus follow face inclusions of codimension one, descending in the dual.

\bibliography{Refs}

\begin{thebibliography}{64}%
\makeatletter
\providecommand \@ifxundefined [1]{%
 \@ifx{#1\undefined}
}%
\providecommand \@ifnum [1]{%
 \ifnum #1\expandafter \@firstoftwo
 \else \expandafter \@secondoftwo
 \fi
}%
\providecommand \@ifx [1]{%
 \ifx #1\expandafter \@firstoftwo
 \else \expandafter \@secondoftwo
 \fi
}%
\providecommand \natexlab [1]{#1}%
\providecommand \enquote  [1]{``#1''}%
\providecommand \bibnamefont  [1]{#1}%
\providecommand \bibfnamefont [1]{#1}%
\providecommand \citenamefont [1]{#1}%
\providecommand \href@noop [0]{\@secondoftwo}%
\providecommand \href [0]{\begingroup \@sanitize@url \@href}%
\providecommand \@href[1]{\@@startlink{#1}\@@href}%
\providecommand \@@href[1]{\endgroup#1\@@endlink}%
\providecommand \@sanitize@url [0]{\catcode `\\12\catcode `\$12\catcode
  `\&12\catcode `\#12\catcode `\^12\catcode `\_12\catcode `\%12\relax}%
\providecommand \@@startlink[1]{}%
\providecommand \@@endlink[0]{}%
\providecommand \url  [0]{\begingroup\@sanitize@url \@url }%
\providecommand \@url [1]{\endgroup\@href {#1}{\urlprefix }}%
\providecommand \urlprefix  [0]{URL }%
\providecommand \Eprint [0]{\href }%
\providecommand \doibase [0]{http://dx.doi.org/}%
\providecommand \selectlanguage [0]{\@gobble}%
\providecommand \bibinfo  [0]{\@secondoftwo}%
\providecommand \bibfield  [0]{\@secondoftwo}%
\providecommand \translation [1]{[#1]}%
\providecommand \BibitemOpen [0]{}%
\providecommand \bibitemStop [0]{}%
\providecommand \bibitemNoStop [0]{.\EOS\space}%
\providecommand \EOS [0]{\spacefactor3000\relax}%
\providecommand \BibitemShut  [1]{\csname bibitem#1\endcsname}%
\let\auto@bib@innerbib\@empty
\bibitem [{\citenamefont {Arkani-Hamed}\ \emph {et~al.}(2017)\citenamefont
  {Arkani-Hamed}, \citenamefont {Benincasa},\ and\ \citenamefont
  {Postnikov}}]{CosmoPolys}%
  \BibitemOpen
  \bibfield  {author} {\bibinfo {author} {\bibfnamefont {N.}~\bibnamefont
  {Arkani-Hamed}}, \bibinfo {author} {\bibfnamefont {P.}~\bibnamefont
  {Benincasa}}, \ and\ \bibinfo {author} {\bibfnamefont {A.}~\bibnamefont
  {Postnikov}},\ }\href@noop {} {\bibfield  {journal} {\bibinfo  {journal}
  {Preprint}\ } (\bibinfo {year} {2017})},\ \Eprint
  {http://arxiv.org/abs/1709.02813} {arXiv:1709.02813 [hep-th]} \BibitemShut
  {NoStop}%
\bibitem [{\citenamefont {Arkani-Hamed}\ \emph
  {et~al.}(2025{\natexlab{a}})\citenamefont {Arkani-Hamed}, \citenamefont
  {Figueiredo},\ and\ \citenamefont {Vaz{\~a}o}}]{Cosmohedron}%
  \BibitemOpen
  \bibfield  {author} {\bibinfo {author} {\bibfnamefont {N.}~\bibnamefont
  {Arkani-Hamed}}, \bibinfo {author} {\bibfnamefont {C.}~\bibnamefont
  {Figueiredo}}, \ and\ \bibinfo {author} {\bibfnamefont {F.}~\bibnamefont
  {Vaz{\~a}o}},\ }\href {\doibase 10.1007/JHEP11(2025)029} {\bibfield
  {journal} {\bibinfo  {journal} {JHEP}\ }\textbf {\bibinfo {volume} {11}},\
  \bibinfo {pages} {029} (\bibinfo {year} {2025}{\natexlab{a}})},\ \Eprint
  {http://arxiv.org/abs/2412.19881} {arXiv:2412.19881 [hep-th]} \BibitemShut
  {NoStop}%
\bibitem [{\citenamefont {Anninos}\ \emph {et~al.}(2015)\citenamefont
  {Anninos}, \citenamefont {Anous}, \citenamefont {Freedman},\ and\
  \citenamefont {Konstantinidis}}]{Anninos:2014lwa}%
  \BibitemOpen
  \bibfield  {author} {\bibinfo {author} {\bibfnamefont {D.}~\bibnamefont
  {Anninos}}, \bibinfo {author} {\bibfnamefont {T.}~\bibnamefont {Anous}},
  \bibinfo {author} {\bibfnamefont {D.~Z.}\ \bibnamefont {Freedman}}, \ and\
  \bibinfo {author} {\bibfnamefont {G.}~\bibnamefont {Konstantinidis}},\ }\href
  {\doibase 10.1088/1475-7516/2015/11/048} {\bibfield  {journal} {\bibinfo
  {journal} {JCAP}\ }\textbf {\bibinfo {volume} {11}},\ \bibinfo {pages} {048}
  (\bibinfo {year} {2015})},\ \Eprint {http://arxiv.org/abs/1406.5490}
  {arXiv:1406.5490 [hep-th]} \BibitemShut {NoStop}%
\bibitem [{\citenamefont {Arkani-Hamed}\ \emph {et~al.}(2020)\citenamefont
  {Arkani-Hamed}, \citenamefont {Baumann}, \citenamefont {Lee},\ and\
  \citenamefont {Pimentel}}]{Arkani-Hamed:2018kmz}%
  \BibitemOpen
  \bibfield  {author} {\bibinfo {author} {\bibfnamefont {N.}~\bibnamefont
  {Arkani-Hamed}}, \bibinfo {author} {\bibfnamefont {D.}~\bibnamefont
  {Baumann}}, \bibinfo {author} {\bibfnamefont {H.}~\bibnamefont {Lee}}, \ and\
  \bibinfo {author} {\bibfnamefont {G.~L.}\ \bibnamefont {Pimentel}},\ }\href
  {\doibase 10.1007/JHEP04(2020)105} {\bibfield  {journal} {\bibinfo  {journal}
  {JHEP}\ }\textbf {\bibinfo {volume} {04}},\ \bibinfo {pages} {105} (\bibinfo
  {year} {2020})},\ \Eprint {http://arxiv.org/abs/1811.00024} {arXiv:1811.00024
  [hep-th]} \BibitemShut {NoStop}%
\bibitem [{\citenamefont {Arkani-Hamed}\ \emph
  {et~al.}(2025{\natexlab{b}})\citenamefont {Arkani-Hamed}, \citenamefont
  {Baumann}, \citenamefont {Hillman}, \citenamefont {Joyce}, \citenamefont
  {Lee},\ and\ \citenamefont {Pimentel}}]{DiffEq_CosmoCorr}%
  \BibitemOpen
  \bibfield  {author} {\bibinfo {author} {\bibfnamefont {N.}~\bibnamefont
  {Arkani-Hamed}}, \bibinfo {author} {\bibfnamefont {D.}~\bibnamefont
  {Baumann}}, \bibinfo {author} {\bibfnamefont {A.}~\bibnamefont {Hillman}},
  \bibinfo {author} {\bibfnamefont {A.}~\bibnamefont {Joyce}}, \bibinfo
  {author} {\bibfnamefont {H.}~\bibnamefont {Lee}}, \ and\ \bibinfo {author}
  {\bibfnamefont {G.~L.}\ \bibnamefont {Pimentel}},\ }\href {\doibase
  10.1007/JHEP09(2025)009} {\bibfield  {journal} {\bibinfo  {journal} {JHEP}\
  }\textbf {\bibinfo {volume} {09}},\ \bibinfo {pages} {009} (\bibinfo {year}
  {2025}{\natexlab{b}})},\ \Eprint {http://arxiv.org/abs/2312.05303}
  {arXiv:2312.05303 [hep-th]} \BibitemShut {NoStop}%
\bibitem [{\citenamefont {Arkani-Hamed}\ \emph
  {et~al.}(2025{\natexlab{c}})\citenamefont {Arkani-Hamed}, \citenamefont
  {Baumann}, \citenamefont {Hillman}, \citenamefont {Joyce}, \citenamefont
  {Lee},\ and\ \citenamefont {Pimentel}}]{KinFlow}%
  \BibitemOpen
  \bibfield  {author} {\bibinfo {author} {\bibfnamefont {N.}~\bibnamefont
  {Arkani-Hamed}}, \bibinfo {author} {\bibfnamefont {D.}~\bibnamefont
  {Baumann}}, \bibinfo {author} {\bibfnamefont {A.}~\bibnamefont {Hillman}},
  \bibinfo {author} {\bibfnamefont {A.}~\bibnamefont {Joyce}}, \bibinfo
  {author} {\bibfnamefont {H.}~\bibnamefont {Lee}}, \ and\ \bibinfo {author}
  {\bibfnamefont {G.~L.}\ \bibnamefont {Pimentel}},\ }\href {\doibase
  10.1103/dsjm-tckw} {\bibfield  {journal} {\bibinfo  {journal} {Phys. Rev.
  Lett.}\ }\textbf {\bibinfo {volume} {135}},\ \bibinfo {pages} {031602}
  (\bibinfo {year} {2025}{\natexlab{c}})},\ \Eprint
  {http://arxiv.org/abs/2312.05300} {arXiv:2312.05300 [hep-th]} \BibitemShut
  {NoStop}%
\bibitem [{\citenamefont {De}\ and\ \citenamefont
  {Pokraka}(2024)}]{De:2023xue}%
  \BibitemOpen
  \bibfield  {author} {\bibinfo {author} {\bibfnamefont {S.}~\bibnamefont
  {De}}\ and\ \bibinfo {author} {\bibfnamefont {A.}~\bibnamefont {Pokraka}},\
  }\href {\doibase 10.1007/JHEP03(2024)156} {\bibfield  {journal} {\bibinfo
  {journal} {JHEP}\ }\textbf {\bibinfo {volume} {03}},\ \bibinfo {pages} {156}
  (\bibinfo {year} {2024})},\ \Eprint {http://arxiv.org/abs/2308.03753}
  {arXiv:2308.03753 [hep-th]} \BibitemShut {NoStop}%
\bibitem [{\citenamefont {Grimm}\ \emph {et~al.}(2024)\citenamefont {Grimm},
  \citenamefont {Hoefnagels},\ and\ \citenamefont {van Vliet}}]{Grimm:2024mbw}%
  \BibitemOpen
  \bibfield  {author} {\bibinfo {author} {\bibfnamefont {T.~W.}\ \bibnamefont
  {Grimm}}, \bibinfo {author} {\bibfnamefont {A.}~\bibnamefont {Hoefnagels}}, \
  and\ \bibinfo {author} {\bibfnamefont {M.}~\bibnamefont {van Vliet}},\ }\href
  {\doibase 10.1103/PhysRevD.110.123531} {\bibfield  {journal} {\bibinfo
  {journal} {Phys. Rev. D}\ }\textbf {\bibinfo {volume} {110}},\ \bibinfo
  {pages} {123531} (\bibinfo {year} {2024})},\ \Eprint
  {http://arxiv.org/abs/2404.03716} {arXiv:2404.03716 [hep-th]} \BibitemShut
  {NoStop}%
\bibitem [{\citenamefont {He}\ \emph {et~al.}(2025)\citenamefont {He},
  \citenamefont {Jiang}, \citenamefont {Liu}, \citenamefont {Yang},\ and\
  \citenamefont {Zhang}}]{He:2024olr}%
  \BibitemOpen
  \bibfield  {author} {\bibinfo {author} {\bibfnamefont {S.}~\bibnamefont
  {He}}, \bibinfo {author} {\bibfnamefont {X.}~\bibnamefont {Jiang}}, \bibinfo
  {author} {\bibfnamefont {J.}~\bibnamefont {Liu}}, \bibinfo {author}
  {\bibfnamefont {Q.}~\bibnamefont {Yang}}, \ and\ \bibinfo {author}
  {\bibfnamefont {Y.-Q.}\ \bibnamefont {Zhang}},\ }\href {\doibase
  10.1007/JHEP01(2025)001} {\bibfield  {journal} {\bibinfo  {journal} {JHEP}\
  }\textbf {\bibinfo {volume} {01}},\ \bibinfo {pages} {001} (\bibinfo {year}
  {2025})},\ \Eprint {http://arxiv.org/abs/2407.17715} {arXiv:2407.17715
  [hep-th]} \BibitemShut {NoStop}%
\bibitem [{\citenamefont {Hang}\ and\ \citenamefont
  {Shen}(2025)}]{Hang:2024xas}%
  \BibitemOpen
  \bibfield  {author} {\bibinfo {author} {\bibfnamefont {Y.}~\bibnamefont
  {Hang}}\ and\ \bibinfo {author} {\bibfnamefont {C.}~\bibnamefont {Shen}},\
  }\href {\doibase 10.1007/JHEP09(2025)209} {\bibfield  {journal} {\bibinfo
  {journal} {JHEP}\ }\textbf {\bibinfo {volume} {09}},\ \bibinfo {pages} {209}
  (\bibinfo {year} {2025})},\ \Eprint {http://arxiv.org/abs/2410.17192}
  {arXiv:2410.17192 [hep-th]} \BibitemShut {NoStop}%
\bibitem [{\citenamefont {Baumann}\ \emph {et~al.}(2025)\citenamefont
  {Baumann}, \citenamefont {Goodhew},\ and\ \citenamefont
  {Lee}}]{Baumann:2024mvm}%
  \BibitemOpen
  \bibfield  {author} {\bibinfo {author} {\bibfnamefont {D.}~\bibnamefont
  {Baumann}}, \bibinfo {author} {\bibfnamefont {H.}~\bibnamefont {Goodhew}}, \
  and\ \bibinfo {author} {\bibfnamefont {H.}~\bibnamefont {Lee}},\ }\href
  {\doibase 10.1007/JHEP07(2025)131} {\bibfield  {journal} {\bibinfo  {journal}
  {JHEP}\ }\textbf {\bibinfo {volume} {07}},\ \bibinfo {pages} {131} (\bibinfo
  {year} {2025})},\ \Eprint {http://arxiv.org/abs/2410.17994} {arXiv:2410.17994
  [hep-th]} \BibitemShut {NoStop}%
\bibitem [{\citenamefont {De}\ and\ \citenamefont
  {Pokraka}(2025)}]{De:2024zic}%
  \BibitemOpen
  \bibfield  {author} {\bibinfo {author} {\bibfnamefont {S.}~\bibnamefont
  {De}}\ and\ \bibinfo {author} {\bibfnamefont {A.}~\bibnamefont {Pokraka}},\
  }\href {\doibase 10.1007/JHEP03(2025)040} {\bibfield  {journal} {\bibinfo
  {journal} {JHEP}\ }\textbf {\bibinfo {volume} {03}},\ \bibinfo {pages} {040}
  (\bibinfo {year} {2025})},\ \Eprint {http://arxiv.org/abs/2411.09695}
  {arXiv:2411.09695 [hep-th]} \BibitemShut {NoStop}%
\bibitem [{\citenamefont {Capuano}\ \emph
  {et~al.}(2025{\natexlab{a}})\citenamefont {Capuano}, \citenamefont {Ferro},
  \citenamefont {Lukowski},\ and\ \citenamefont {Palazio}}]{Capuano:2025ehm}%
  \BibitemOpen
  \bibfield  {author} {\bibinfo {author} {\bibfnamefont {M.}~\bibnamefont
  {Capuano}}, \bibinfo {author} {\bibfnamefont {L.}~\bibnamefont {Ferro}},
  \bibinfo {author} {\bibfnamefont {T.}~\bibnamefont {Lukowski}}, \ and\
  \bibinfo {author} {\bibfnamefont {A.}~\bibnamefont {Palazio}},\ }\href@noop
  {} {\  (\bibinfo {year} {2025}{\natexlab{a}})},\ \Eprint
  {http://arxiv.org/abs/2505.14609} {arXiv:2505.14609 [hep-th]} \BibitemShut
  {NoStop}%
\bibitem [{\citenamefont {Hang}\ and\ \citenamefont
  {Shen}(2026)}]{Hang:2026men}%
  \BibitemOpen
  \bibfield  {author} {\bibinfo {author} {\bibfnamefont {Y.}~\bibnamefont
  {Hang}}\ and\ \bibinfo {author} {\bibfnamefont {C.}~\bibnamefont {Shen}},\
  }\href@noop {} {\  (\bibinfo {year} {2026})},\ \Eprint
  {http://arxiv.org/abs/2605.30797} {arXiv:2605.30797 [hep-th]} \BibitemShut
  {NoStop}%
\bibitem [{\citenamefont {Benincasa}\ and\ \citenamefont
  {Dian}(2025)}]{GeometryCosmoCorr}%
  \BibitemOpen
  \bibfield  {author} {\bibinfo {author} {\bibfnamefont {P.}~\bibnamefont
  {Benincasa}}\ and\ \bibinfo {author} {\bibfnamefont {G.}~\bibnamefont
  {Dian}},\ }\href {\doibase 10.21468/SciPostPhys.18.3.105} {\bibfield
  {journal} {\bibinfo  {journal} {SciPost Phys.}\ }\textbf {\bibinfo {volume}
  {18}},\ \bibinfo {pages} {105} (\bibinfo {year} {2025})},\ \Eprint
  {http://arxiv.org/abs/2401.05207} {arXiv:2401.05207 [hep-th]} \BibitemShut
  {NoStop}%
\bibitem [{\citenamefont {Benincasa}\ and\ \citenamefont
  {Vaz{\~a}o}(2025{\natexlab{a}})}]{Benincasa:2024lxe}%
  \BibitemOpen
  \bibfield  {author} {\bibinfo {author} {\bibfnamefont {P.}~\bibnamefont
  {Benincasa}}\ and\ \bibinfo {author} {\bibfnamefont {F.}~\bibnamefont
  {Vaz{\~a}o}},\ }\href {\doibase 10.21468/SciPostPhys.19.2.029} {\bibfield
  {journal} {\bibinfo  {journal} {SciPost Phys.}\ }\textbf {\bibinfo {volume}
  {19}},\ \bibinfo {pages} {029} (\bibinfo {year} {2025}{\natexlab{a}})},\
  \Eprint {http://arxiv.org/abs/2402.06558} {arXiv:2402.06558 [hep-th]}
  \BibitemShut {NoStop}%
\bibitem [{\citenamefont {Goodhew}\ \emph
  {et~al.}(2021{\natexlab{a}})\citenamefont {Goodhew}, \citenamefont
  {Jazayeri},\ and\ \citenamefont {Pajer}}]{Goodhew:2020hob}%
  \BibitemOpen
  \bibfield  {author} {\bibinfo {author} {\bibfnamefont {H.}~\bibnamefont
  {Goodhew}}, \bibinfo {author} {\bibfnamefont {S.}~\bibnamefont {Jazayeri}}, \
  and\ \bibinfo {author} {\bibfnamefont {E.}~\bibnamefont {Pajer}},\ }\href
  {\doibase 10.1088/1475-7516/2021/04/021} {\bibfield  {journal} {\bibinfo
  {journal} {JCAP}\ }\textbf {\bibinfo {volume} {04}},\ \bibinfo {pages} {021}
  (\bibinfo {year} {2021}{\natexlab{a}})},\ \Eprint
  {http://arxiv.org/abs/2009.02898} {arXiv:2009.02898 [hep-th]} \BibitemShut
  {NoStop}%
\bibitem [{\citenamefont {Benincasa}(2022)}]{CosmoReview}%
  \BibitemOpen
  \bibfield  {author} {\bibinfo {author} {\bibfnamefont {P.}~\bibnamefont
  {Benincasa}},\ }\href {\doibase 10.1142/S0217751X22300101} {\  (\bibinfo
  {year} {2022}),\ 10.1142/S0217751X22300101},\ \Eprint
  {http://arxiv.org/abs/2203.15330} {arXiv:2203.15330 [hep-th]} \BibitemShut
  {NoStop}%
\bibitem [{\citenamefont {Benincasa}\ and\ \citenamefont
  {Vaz{\~a}o}(2025{\natexlab{b}})}]{IRSub}%
  \BibitemOpen
  \bibfield  {author} {\bibinfo {author} {\bibfnamefont {P.}~\bibnamefont
  {Benincasa}}\ and\ \bibinfo {author} {\bibfnamefont {F.}~\bibnamefont
  {Vaz{\~a}o}},\ }\href {\doibase 10.21468/SciPostPhys.18.6.176} {\bibfield
  {journal} {\bibinfo  {journal} {SciPost Phys.}\ }\textbf {\bibinfo {volume}
  {18}},\ \bibinfo {pages} {176} (\bibinfo {year} {2025}{\natexlab{b}})},\
  \Eprint {http://arxiv.org/abs/2405.19979} {arXiv:2405.19979 [hep-th]}
  \BibitemShut {NoStop}%
\bibitem [{\citenamefont {Melville}\ and\ \citenamefont
  {Pajer}(2021)}]{MelvillePajer}%
  \BibitemOpen
  \bibfield  {author} {\bibinfo {author} {\bibfnamefont {S.}~\bibnamefont
  {Melville}}\ and\ \bibinfo {author} {\bibfnamefont {E.}~\bibnamefont
  {Pajer}},\ }\href {\doibase 10.1007/JHEP05(2021)249} {\bibfield  {journal}
  {\bibinfo  {journal} {JHEP}\ }\textbf {\bibinfo {volume} {05}},\ \bibinfo
  {pages} {249} (\bibinfo {year} {2021})},\ \Eprint
  {http://arxiv.org/abs/2103.09832} {arXiv:2103.09832 [hep-th]} \BibitemShut
  {NoStop}%
\bibitem [{\citenamefont {Jazayeri}\ \emph {et~al.}(2021)\citenamefont
  {Jazayeri}, \citenamefont {Pajer},\ and\ \citenamefont
  {Stefanyszyn}}]{PajerUnitarityLocality}%
  \BibitemOpen
  \bibfield  {author} {\bibinfo {author} {\bibfnamefont {S.}~\bibnamefont
  {Jazayeri}}, \bibinfo {author} {\bibfnamefont {E.}~\bibnamefont {Pajer}}, \
  and\ \bibinfo {author} {\bibfnamefont {D.}~\bibnamefont {Stefanyszyn}},\
  }\href {\doibase 10.1007/JHEP10(2021)065} {\bibfield  {journal} {\bibinfo
  {journal} {JHEP}\ }\textbf {\bibinfo {volume} {10}},\ \bibinfo {pages} {065}
  (\bibinfo {year} {2021})},\ \Eprint {http://arxiv.org/abs/2103.08649}
  {arXiv:2103.08649 [hep-th]} \BibitemShut {NoStop}%
\bibitem [{\citenamefont {Goodhew}\ \emph
  {et~al.}(2021{\natexlab{b}})\citenamefont {Goodhew}, \citenamefont
  {Jazayeri}, \citenamefont {Lee},\ and\ \citenamefont
  {Pajer}}]{GoodhewCutCosmoCorr}%
  \BibitemOpen
  \bibfield  {author} {\bibinfo {author} {\bibfnamefont {H.}~\bibnamefont
  {Goodhew}}, \bibinfo {author} {\bibfnamefont {S.}~\bibnamefont {Jazayeri}},
  \bibinfo {author} {\bibfnamefont {M.~H.~G.}\ \bibnamefont {Lee}}, \ and\
  \bibinfo {author} {\bibfnamefont {E.}~\bibnamefont {Pajer}},\ }\href
  {\doibase 10.1088/1475-7516/2021/08/003} {\bibfield  {journal} {\bibinfo
  {journal} {JCAP}\ }\textbf {\bibinfo {volume} {08}},\ \bibinfo {pages} {003}
  (\bibinfo {year} {2021}{\natexlab{b}})},\ \Eprint
  {http://arxiv.org/abs/2104.06587} {arXiv:2104.06587 [hep-th]} \BibitemShut
  {NoStop}%
\bibitem [{\citenamefont {Melville}\ and\ \citenamefont
  {Pimentel}(2024)}]{CosmoSMatrix}%
  \BibitemOpen
  \bibfield  {author} {\bibinfo {author} {\bibfnamefont {S.}~\bibnamefont
  {Melville}}\ and\ \bibinfo {author} {\bibfnamefont {G.~L.}\ \bibnamefont
  {Pimentel}},\ }\href {\doibase 10.1007/JHEP08(2024)211} {\bibfield  {journal}
  {\bibinfo  {journal} {JHEP}\ }\textbf {\bibinfo {volume} {08}},\ \bibinfo
  {pages} {211} (\bibinfo {year} {2024})},\ \Eprint
  {http://arxiv.org/abs/2404.05712} {arXiv:2404.05712 [hep-th]} \BibitemShut
  {NoStop}%
\bibitem [{\citenamefont {Heckelbacher}\ \emph {et~al.}(2022)\citenamefont
  {Heckelbacher}, \citenamefont {Sachs}, \citenamefont {Skvortsov},\ and\
  \citenamefont {Vanhove}}]{Sachs2}%
  \BibitemOpen
  \bibfield  {author} {\bibinfo {author} {\bibfnamefont {T.}~\bibnamefont
  {Heckelbacher}}, \bibinfo {author} {\bibfnamefont {I.}~\bibnamefont {Sachs}},
  \bibinfo {author} {\bibfnamefont {E.}~\bibnamefont {Skvortsov}}, \ and\
  \bibinfo {author} {\bibfnamefont {P.}~\bibnamefont {Vanhove}},\ }\href
  {\doibase 10.1007/JHEP08(2022)139} {\bibfield  {journal} {\bibinfo  {journal}
  {JHEP}\ }\textbf {\bibinfo {volume} {08}},\ \bibinfo {pages} {139} (\bibinfo
  {year} {2022})},\ \Eprint {http://arxiv.org/abs/2204.07217} {arXiv:2204.07217
  [hep-th]} \BibitemShut {NoStop}%
\bibitem [{\citenamefont {Agui~Salcedo}\ and\ \citenamefont
  {Melville}(2023)}]{CosmoTreeTheo}%
  \BibitemOpen
  \bibfield  {author} {\bibinfo {author} {\bibfnamefont {S.}~\bibnamefont
  {Agui~Salcedo}}\ and\ \bibinfo {author} {\bibfnamefont {S.}~\bibnamefont
  {Melville}},\ }\href {\doibase 10.1007/JHEP12(2023)076} {\bibfield  {journal}
  {\bibinfo  {journal} {JHEP}\ }\textbf {\bibinfo {volume} {12}},\ \bibinfo
  {pages} {076} (\bibinfo {year} {2023})},\ \Eprint
  {http://arxiv.org/abs/2308.00680} {arXiv:2308.00680 [hep-th]} \BibitemShut
  {NoStop}%
\bibitem [{\citenamefont {Meltzer}(2021)}]{Meltzer}%
  \BibitemOpen
  \bibfield  {author} {\bibinfo {author} {\bibfnamefont {D.}~\bibnamefont
  {Meltzer}},\ }\href {\doibase 10.1088/1475-7516/2021/12/018} {\bibfield
  {journal} {\bibinfo  {journal} {JCAP}\ }\textbf {\bibinfo {volume} {12}},\
  \bibinfo {pages} {018} (\bibinfo {year} {2021})},\ \Eprint
  {http://arxiv.org/abs/2107.10266} {arXiv:2107.10266 [hep-th]} \BibitemShut
  {NoStop}%
\bibitem [{\citenamefont {Bittermann}\ and\ \citenamefont
  {Joyce}(2023)}]{Bittermann}%
  \BibitemOpen
  \bibfield  {author} {\bibinfo {author} {\bibfnamefont {N.}~\bibnamefont
  {Bittermann}}\ and\ \bibinfo {author} {\bibfnamefont {A.}~\bibnamefont
  {Joyce}},\ }\href {\doibase 10.1007/JHEP03(2023)092} {\bibfield  {journal}
  {\bibinfo  {journal} {JHEP}\ }\textbf {\bibinfo {volume} {03}},\ \bibinfo
  {pages} {092} (\bibinfo {year} {2023})},\ \Eprint
  {http://arxiv.org/abs/2203.05576} {arXiv:2203.05576 [hep-th]} \BibitemShut
  {NoStop}%
\bibitem [{\citenamefont {C\'espedes}\ \emph {et~al.}(2021)\citenamefont
  {C\'espedes}, \citenamefont {Davis},\ and\ \citenamefont
  {Melville}}]{CespedesScott}%
  \BibitemOpen
  \bibfield  {author} {\bibinfo {author} {\bibfnamefont {S.}~\bibnamefont
  {C\'espedes}}, \bibinfo {author} {\bibfnamefont {A.-C.}\ \bibnamefont
  {Davis}}, \ and\ \bibinfo {author} {\bibfnamefont {S.}~\bibnamefont
  {Melville}},\ }\href {\doibase 10.1007/JHEP02(2021)012} {\bibfield  {journal}
  {\bibinfo  {journal} {JHEP}\ }\textbf {\bibinfo {volume} {02}},\ \bibinfo
  {pages} {012} (\bibinfo {year} {2021})},\ \Eprint
  {http://arxiv.org/abs/2009.07874} {arXiv:2009.07874 [hep-th]} \BibitemShut
  {NoStop}%
\bibitem [{\citenamefont {Chowdhury}\ \emph {et~al.}(2025)\citenamefont
  {Chowdhury}, \citenamefont {Lipstein}, \citenamefont {Marshall},
  \citenamefont {Mei},\ and\ \citenamefont {Sachs}}]{Sachs3}%
  \BibitemOpen
  \bibfield  {author} {\bibinfo {author} {\bibfnamefont {C.}~\bibnamefont
  {Chowdhury}}, \bibinfo {author} {\bibfnamefont {A.}~\bibnamefont {Lipstein}},
  \bibinfo {author} {\bibfnamefont {J.}~\bibnamefont {Marshall}}, \bibinfo
  {author} {\bibfnamefont {J.}~\bibnamefont {Mei}}, \ and\ \bibinfo {author}
  {\bibfnamefont {I.}~\bibnamefont {Sachs}},\ }\href@noop {} {\  (\bibinfo
  {year} {2025})},\ \Eprint {http://arxiv.org/abs/2503.10598} {arXiv:2503.10598
  [hep-th]} \BibitemShut {NoStop}%
\bibitem [{\citenamefont {Thavanesan}(2025)}]{Thavanesan:2025kyc}%
  \BibitemOpen
  \bibfield  {author} {\bibinfo {author} {\bibfnamefont {A.}~\bibnamefont
  {Thavanesan}},\ }\href@noop {} {\  (\bibinfo {year} {2025})},\ \Eprint
  {http://arxiv.org/abs/2501.06383} {arXiv:2501.06383 [hep-th]} \BibitemShut
  {NoStop}%
\bibitem [{\citenamefont {Goodhew}\ \emph {et~al.}(2024)\citenamefont
  {Goodhew}, \citenamefont {Thavanesan},\ and\ \citenamefont
  {Wall}}]{Goodhew:2024eup}%
  \BibitemOpen
  \bibfield  {author} {\bibinfo {author} {\bibfnamefont {H.}~\bibnamefont
  {Goodhew}}, \bibinfo {author} {\bibfnamefont {A.}~\bibnamefont {Thavanesan}},
  \ and\ \bibinfo {author} {\bibfnamefont {A.~C.}\ \bibnamefont {Wall}},\
  }\href@noop {} {\  (\bibinfo {year} {2024})},\ \Eprint
  {http://arxiv.org/abs/2408.17406} {arXiv:2408.17406 [hep-th]} \BibitemShut
  {NoStop}%
\bibitem [{\citenamefont {Forcey}\ \emph {et~al.}(2025)\citenamefont {Forcey},
  \citenamefont {Glew},\ and\ \citenamefont {Kim}}]{Forcey:2025voc}%
  \BibitemOpen
  \bibfield  {author} {\bibinfo {author} {\bibfnamefont {S.}~\bibnamefont
  {Forcey}}, \bibinfo {author} {\bibfnamefont {R.}~\bibnamefont {Glew}}, \ and\
  \bibinfo {author} {\bibfnamefont {H.}~\bibnamefont {Kim}},\ }\href {\doibase
  10.1088/1751-8121/ae1b4e} {\bibfield  {journal} {\bibinfo  {journal} {J.
  Phys. A}\ }\textbf {\bibinfo {volume} {58}},\ \bibinfo {pages} {465403}
  (\bibinfo {year} {2025})},\ \Eprint {http://arxiv.org/abs/2507.09736}
  {arXiv:2507.09736 [hep-th]} \BibitemShut {NoStop}%
\bibitem [{\citenamefont {Glew}\ and\ \citenamefont
  {Pokraka}(2026)}]{Glew:2025ypb}%
  \BibitemOpen
  \bibfield  {author} {\bibinfo {author} {\bibfnamefont {R.}~\bibnamefont
  {Glew}}\ and\ \bibinfo {author} {\bibfnamefont {A.}~\bibnamefont {Pokraka}},\
  }\href {\doibase 10.1007/JHEP06(2026)158} {\bibfield  {journal} {\bibinfo
  {journal} {JHEP}\ }\textbf {\bibinfo {volume} {06}},\ \bibinfo {pages} {158}
  (\bibinfo {year} {2026})},\ \Eprint {http://arxiv.org/abs/2508.11568}
  {arXiv:2508.11568 [hep-th]} \BibitemShut {NoStop}%
\bibitem [{\citenamefont {De}\ \emph {et~al.}(2025)\citenamefont {De},
  \citenamefont {Paranjape}, \citenamefont {Pokraka}, \citenamefont
  {Spradlin},\ and\ \citenamefont {Volovich}}]{HiddenZerosWF}%
  \BibitemOpen
  \bibfield  {author} {\bibinfo {author} {\bibfnamefont {S.}~\bibnamefont
  {De}}, \bibinfo {author} {\bibfnamefont {S.}~\bibnamefont {Paranjape}},
  \bibinfo {author} {\bibfnamefont {A.}~\bibnamefont {Pokraka}}, \bibinfo
  {author} {\bibfnamefont {M.}~\bibnamefont {Spradlin}}, \ and\ \bibinfo
  {author} {\bibfnamefont {A.}~\bibnamefont {Volovich}},\ }\href {\doibase
  10.1007/JHEP07(2025)174} {\bibfield  {journal} {\bibinfo  {journal} {JHEP}\
  }\textbf {\bibinfo {volume} {07}},\ \bibinfo {pages} {174} (\bibinfo {year}
  {2025})},\ \Eprint {http://arxiv.org/abs/2503.23579} {arXiv:2503.23579
  [hep-th]} \BibitemShut {NoStop}%
\bibitem [{\citenamefont {Ardila-Mantilla}\ \emph {et~al.}(2026)\citenamefont
  {Ardila-Mantilla}, \citenamefont {Arkani-Hamed}, \citenamefont {Figueiredo},\
  and\ \citenamefont {Vaz{\~a}o}}]{Ardila-Mantilla:2026cbo}%
  \BibitemOpen
  \bibfield  {author} {\bibinfo {author} {\bibfnamefont {F.}~\bibnamefont
  {Ardila-Mantilla}}, \bibinfo {author} {\bibfnamefont {N.}~\bibnamefont
  {Arkani-Hamed}}, \bibinfo {author} {\bibfnamefont {C.}~\bibnamefont
  {Figueiredo}}, \ and\ \bibinfo {author} {\bibfnamefont {F.}~\bibnamefont
  {Vaz{\~a}o}},\ }\href@noop {} {\  (\bibinfo {year} {2026})},\ \Eprint
  {http://arxiv.org/abs/2603.03425} {arXiv:2603.03425 [math.CO]} \BibitemShut
  {NoStop}%
\bibitem [{\citenamefont {Benincasa}\ and\ \citenamefont
  {Vaz{\~a}o}(2025{\natexlab{c}})}]{Benincasa:2025uie}%
  \BibitemOpen
  \bibfield  {author} {\bibinfo {author} {\bibfnamefont {P.}~\bibnamefont
  {Benincasa}}\ and\ \bibinfo {author} {\bibfnamefont {F.}~\bibnamefont
  {Vaz{\~a}o}},\ }\href {\doibase 10.1007/978-3-031-90352-6_4} {\bibfield
  {journal} {\bibinfo  {journal} {Lect. Notes Phys.}\ }\textbf {\bibinfo
  {volume} {1041}},\ \bibinfo {pages} {131} (\bibinfo {year}
  {2025}{\natexlab{c}})}\BibitemShut {NoStop}%
\bibitem [{\citenamefont {Glew}\ and\ \citenamefont
  {Lukowski}(2025)}]{Glew:2025otn}%
  \BibitemOpen
  \bibfield  {author} {\bibinfo {author} {\bibfnamefont {R.}~\bibnamefont
  {Glew}}\ and\ \bibinfo {author} {\bibfnamefont {T.}~\bibnamefont
  {Lukowski}},\ }\href {\doibase 10.1007/JHEP09(2025)074} {\bibfield  {journal}
  {\bibinfo  {journal} {JHEP}\ }\textbf {\bibinfo {volume} {09}},\ \bibinfo
  {pages} {074} (\bibinfo {year} {2025})},\ \Eprint
  {http://arxiv.org/abs/2502.17564} {arXiv:2502.17564 [hep-th]} \BibitemShut
  {NoStop}%
\bibitem [{\citenamefont {Glew}(2025{\natexlab{a}})}]{Glew:2025ugf}%
  \BibitemOpen
  \bibfield  {author} {\bibinfo {author} {\bibfnamefont {R.}~\bibnamefont
  {Glew}},\ }\href {\doibase 10.1007/JHEP07(2025)064} {\bibfield  {journal}
  {\bibinfo  {journal} {JHEP}\ }\textbf {\bibinfo {volume} {07}},\ \bibinfo
  {pages} {064} (\bibinfo {year} {2025}{\natexlab{a}})},\ \Eprint
  {http://arxiv.org/abs/2503.13596} {arXiv:2503.13596 [hep-th]} \BibitemShut
  {NoStop}%
\bibitem [{\citenamefont {Raman}\ and\ \citenamefont
  {Yang}(2025)}]{Raman:2025tsg}%
  \BibitemOpen
  \bibfield  {author} {\bibinfo {author} {\bibfnamefont {P.}~\bibnamefont
  {Raman}}\ and\ \bibinfo {author} {\bibfnamefont {Q.}~\bibnamefont {Yang}},\
  }\href@noop {} {\  (\bibinfo {year} {2025})},\ \Eprint
  {http://arxiv.org/abs/2508.13126} {arXiv:2508.13126 [hep-th]} \BibitemShut
  {NoStop}%
\bibitem [{\citenamefont {Xianyu}\ and\ \citenamefont
  {Zang}(2025)}]{Xianyu:2025lbk}%
  \BibitemOpen
  \bibfield  {author} {\bibinfo {author} {\bibfnamefont {Z.-Z.}\ \bibnamefont
  {Xianyu}}\ and\ \bibinfo {author} {\bibfnamefont {J.}~\bibnamefont {Zang}},\
  }\href@noop {} {\  (\bibinfo {year} {2025})},\ \Eprint
  {http://arxiv.org/abs/2511.08677} {arXiv:2511.08677 [hep-th]} \BibitemShut
  {NoStop}%
\bibitem [{\citenamefont {Benincasa}(2019)}]{Benincasa:2019vqr}%
  \BibitemOpen
  \bibfield  {author} {\bibinfo {author} {\bibfnamefont {P.}~\bibnamefont
  {Benincasa}},\ }\href@noop {} {\  (\bibinfo {year} {2019})},\ \Eprint
  {http://arxiv.org/abs/1909.02517} {arXiv:1909.02517 [hep-th]} \BibitemShut
  {NoStop}%
\bibitem [{\citenamefont {Fan}\ and\ \citenamefont
  {Xianyu}(2024)}]{Fan:2024iek}%
  \BibitemOpen
  \bibfield  {author} {\bibinfo {author} {\bibfnamefont {B.}~\bibnamefont
  {Fan}}\ and\ \bibinfo {author} {\bibfnamefont {Z.-Z.}\ \bibnamefont
  {Xianyu}},\ }\href {\doibase 10.1007/JHEP12(2024)042} {\bibfield  {journal}
  {\bibinfo  {journal} {JHEP}\ }\textbf {\bibinfo {volume} {12}},\ \bibinfo
  {pages} {042} (\bibinfo {year} {2024})},\ \Eprint
  {http://arxiv.org/abs/2403.07050} {arXiv:2403.07050 [hep-th]} \BibitemShut
  {NoStop}%
\bibitem [{\citenamefont {Figueiredo}\ and\ \citenamefont
  {Vaz{\~a}o}(2026)}]{Figueiredo:2025daa}%
  \BibitemOpen
  \bibfield  {author} {\bibinfo {author} {\bibfnamefont {C.}~\bibnamefont
  {Figueiredo}}\ and\ \bibinfo {author} {\bibfnamefont {F.}~\bibnamefont
  {Vaz{\~a}o}},\ }\href {\doibase 10.1103/bq27-6d26} {\bibfield  {journal}
  {\bibinfo  {journal} {Phys. Rev. D}\ }\textbf {\bibinfo {volume} {113}},\
  \bibinfo {pages} {025005} (\bibinfo {year} {2026})},\ \Eprint
  {http://arxiv.org/abs/2506.19907} {arXiv:2506.19907 [hep-th]} \BibitemShut
  {NoStop}%
\bibitem [{\citenamefont {Figueiredo}\ \emph {et~al.}(2026)\citenamefont
  {Figueiredo}, \citenamefont {Mei}, \citenamefont {Mo},\ and\ \citenamefont
  {Vaz{\~a}o}}]{Figueiredo:2026tcj}%
  \BibitemOpen
  \bibfield  {author} {\bibinfo {author} {\bibfnamefont {C.}~\bibnamefont
  {Figueiredo}}, \bibinfo {author} {\bibfnamefont {J.}~\bibnamefont {Mei}},
  \bibinfo {author} {\bibfnamefont {Y.}~\bibnamefont {Mo}}, \ and\ \bibinfo
  {author} {\bibfnamefont {F.}~\bibnamefont {Vaz{\~a}o}},\ }\href@noop {} {\
  (\bibinfo {year} {2026})},\ \Eprint {http://arxiv.org/abs/2610.08904}
  {arXiv:2610.08904 [hep-th]} \BibitemShut {NoStop}%
\bibitem [{\citenamefont {Zhu}(2026)}]{Zhu:2026xil}%
  \BibitemOpen
  \bibfield  {author} {\bibinfo {author} {\bibfnamefont {F.}~\bibnamefont
  {Zhu}},\ }\href@noop {} {\  (\bibinfo {year} {2026})},\ \Eprint
  {http://arxiv.org/abs/2610.40412} {arXiv:2610.40412 [hep-th]} \BibitemShut
  {NoStop}%
\bibitem [{\citenamefont {Glew}(2025{\natexlab{b}})}]{Glew:2025arc}%
  \BibitemOpen
  \bibfield  {author} {\bibinfo {author} {\bibfnamefont {R.}~\bibnamefont
  {Glew}},\ }\href {\doibase 10.1103/cg2r-gtkt} {\bibfield  {journal} {\bibinfo
   {journal} {Phys. Rev. D}\ }\textbf {\bibinfo {volume} {112}},\ \bibinfo
  {pages} {L061302} (\bibinfo {year} {2025}{\natexlab{b}})},\ \Eprint
  {http://arxiv.org/abs/2507.07199} {arXiv:2507.07199 [hep-th]} \BibitemShut
  {NoStop}%
\bibitem [{\citenamefont {Glew}(2026)}]{Glew:2026von}%
  \BibitemOpen
  \bibfield  {author} {\bibinfo {author} {\bibfnamefont {R.}~\bibnamefont
  {Glew}},\ }\href {\doibase 10.1103/39dm-2rsw} {\bibfield  {journal} {\bibinfo
   {journal} {Phys. Rev. Lett.}\ }\textbf {\bibinfo {volume} {137}},\ \bibinfo
  {pages} {161603} (\bibinfo {year} {2026})},\ \Eprint
  {http://arxiv.org/abs/2601.18903} {arXiv:2601.18903 [hep-th]} \BibitemShut
  {NoStop}%
\bibitem [{\citenamefont {Arkani-Hamed}\ \emph
  {et~al.}(2026{\natexlab{a}})\citenamefont {Arkani-Hamed}, \citenamefont
  {Glew},\ and\ \citenamefont {Vaz{\~a}o}}]{Arkani-Hamed:2025mce}%
  \BibitemOpen
  \bibfield  {author} {\bibinfo {author} {\bibfnamefont {N.}~\bibnamefont
  {Arkani-Hamed}}, \bibinfo {author} {\bibfnamefont {R.}~\bibnamefont {Glew}},
  \ and\ \bibinfo {author} {\bibfnamefont {F.}~\bibnamefont {Vaz{\~a}o}},\
  }\href {\doibase 10.1103/sgm7-181s} {\bibfield  {journal} {\bibinfo
  {journal} {Phys. Rev. Lett.}\ }\textbf {\bibinfo {volume} {137}},\ \bibinfo
  {pages} {061601} (\bibinfo {year} {2026}{\natexlab{a}})},\ \Eprint
  {http://arxiv.org/abs/2512.23795} {arXiv:2512.23795 [hep-th]} \BibitemShut
  {NoStop}%
\bibitem [{\citenamefont {Baumann}\ \emph
  {et~al.}(2026{\natexlab{a}})\citenamefont {Baumann}, \citenamefont {Goodhew},
  \citenamefont {Joyce}, \citenamefont {Lee}, \citenamefont {Pimentel},\ and\
  \citenamefont {Westerdijk}}]{Baumann:2025qjx}%
  \BibitemOpen
  \bibfield  {author} {\bibinfo {author} {\bibfnamefont {D.}~\bibnamefont
  {Baumann}}, \bibinfo {author} {\bibfnamefont {H.}~\bibnamefont {Goodhew}},
  \bibinfo {author} {\bibfnamefont {A.}~\bibnamefont {Joyce}}, \bibinfo
  {author} {\bibfnamefont {H.}~\bibnamefont {Lee}}, \bibinfo {author}
  {\bibfnamefont {G.~L.}\ \bibnamefont {Pimentel}}, \ and\ \bibinfo {author}
  {\bibfnamefont {T.}~\bibnamefont {Westerdijk}},\ }\href {\doibase
  10.1007/JHEP05(2026)211} {\bibfield  {journal} {\bibinfo  {journal} {JHEP}\
  }\textbf {\bibinfo {volume} {05}},\ \bibinfo {pages} {211} (\bibinfo {year}
  {2026}{\natexlab{a}})},\ \Eprint {http://arxiv.org/abs/2504.14890}
  {arXiv:2504.14890 [hep-th]} \BibitemShut {NoStop}%
\bibitem [{Note1()}]{Note1}%
  \BibitemOpen
  \bibinfo {note} {We consider connected graphs with at least one edge and
  exclude graphs containing one-cycles.}\BibitemShut {Stop}%
\bibitem [{Note2()}]{Note2}%
  \BibitemOpen
  \bibinfo {note} {For loop graphs, $\psi _G^{\protect \mathrm {flat}}$ is the
  integrand of the loop-momentum integral.}\BibitemShut {Stop}%
\bibitem [{\citenamefont {Arkani-Hamed}\ \emph
  {et~al.}(2026{\natexlab{b}})\citenamefont {Arkani-Hamed}, \citenamefont
  {Figueiredo}, \citenamefont {Glew},\ and\ \citenamefont {Vaz{\~a}o}}]{Time}%
  \BibitemOpen
  \bibfield  {author} {\bibinfo {author} {\bibfnamefont {N.}~\bibnamefont
  {Arkani-Hamed}}, \bibinfo {author} {\bibfnamefont {C.}~\bibnamefont
  {Figueiredo}}, \bibinfo {author} {\bibfnamefont {R.}~\bibnamefont {Glew}}, \
  and\ \bibinfo {author} {\bibfnamefont {F.}~\bibnamefont {Vaz{\~a}o}},\
  }\href@noop {} {\  (\bibinfo {year} {2026}{\natexlab{b}})},\ \Eprint
  {http://arxiv.org/abs/2611.41424} {arXiv:2611.41424 [hep-th]} \BibitemShut
  {NoStop}%
\bibitem [{\citenamefont {Hillman}(2019)}]{Hillman:2019wgh}%
  \BibitemOpen
  \bibfield  {author} {\bibinfo {author} {\bibfnamefont {A.}~\bibnamefont
  {Hillman}},\ }\href@noop {} {\  (\bibinfo {year} {2019})},\ \Eprint
  {http://arxiv.org/abs/1912.09450} {arXiv:1912.09450 [hep-th]} \BibitemShut
  {NoStop}%
\bibitem [{\citenamefont {Fu}\ and\ \citenamefont {Liu}(2026)}]{Fu:2026dqb}%
  \BibitemOpen
  \bibfield  {author} {\bibinfo {author} {\bibfnamefont {Y.}~\bibnamefont
  {Fu}}\ and\ \bibinfo {author} {\bibfnamefont {J.}~\bibnamefont {Liu}},\
  }\href@noop {} {\  (\bibinfo {year} {2026})},\ \Eprint
  {http://arxiv.org/abs/2603.25698} {arXiv:2603.25698 [hep-th]} \BibitemShut
  {NoStop}%
\bibitem [{\citenamefont {Ferro}\ \emph
  {et~al.}(2026{\natexlab{a}})\citenamefont {Ferro}, \citenamefont {Lukowski},
  \citenamefont {Paranjape}, \citenamefont {Ren}, \citenamefont {Spradlin},
  \citenamefont {Volovich}, \citenamefont {Weng},\ and\ \citenamefont
  {Zhang}}]{Ferro:2026rrf}%
  \BibitemOpen
  \bibfield  {author} {\bibinfo {author} {\bibfnamefont {L.}~\bibnamefont
  {Ferro}}, \bibinfo {author} {\bibfnamefont {T.}~\bibnamefont {Lukowski}},
  \bibinfo {author} {\bibfnamefont {S.}~\bibnamefont {Paranjape}}, \bibinfo
  {author} {\bibfnamefont {L.}~\bibnamefont {Ren}}, \bibinfo {author}
  {\bibfnamefont {M.}~\bibnamefont {Spradlin}}, \bibinfo {author}
  {\bibfnamefont {A.}~\bibnamefont {Volovich}}, \bibinfo {author}
  {\bibfnamefont {H.-C.}\ \bibnamefont {Weng}}, \ and\ \bibinfo {author}
  {\bibfnamefont {Y.-Q.}\ \bibnamefont {Zhang}},\ }\href@noop {} {\  (\bibinfo
  {year} {2026}{\natexlab{a}})},\ \Eprint {http://arxiv.org/abs/2610.06772}
  {arXiv:2610.06772 [hep-th]} \BibitemShut {NoStop}%
\bibitem [{\citenamefont {Ferro}\ \emph
  {et~al.}(2026{\natexlab{b}})\citenamefont {Ferro}, \citenamefont {Lukowski},
  \citenamefont {Ren}, \citenamefont {Spradlin}, \citenamefont {Volovich},
  \citenamefont {Weng},\ and\ \citenamefont {Zhang}}]{Ferro:2026oph}%
  \BibitemOpen
  \bibfield  {author} {\bibinfo {author} {\bibfnamefont {L.}~\bibnamefont
  {Ferro}}, \bibinfo {author} {\bibfnamefont {T.}~\bibnamefont {Lukowski}},
  \bibinfo {author} {\bibfnamefont {L.}~\bibnamefont {Ren}}, \bibinfo {author}
  {\bibfnamefont {M.}~\bibnamefont {Spradlin}}, \bibinfo {author}
  {\bibfnamefont {A.}~\bibnamefont {Volovich}}, \bibinfo {author}
  {\bibfnamefont {H.-C.}\ \bibnamefont {Weng}}, \ and\ \bibinfo {author}
  {\bibfnamefont {Y.-Q.}\ \bibnamefont {Zhang}},\ }\href@noop {} {\  (\bibinfo
  {year} {2026}{\natexlab{b}})},\ \Eprint {http://arxiv.org/abs/2605.06542}
  {arXiv:2605.06542 [hep-th]} \BibitemShut {NoStop}%
\bibitem [{\citenamefont {Paranjape}\ \emph {et~al.}(2026)\citenamefont
  {Paranjape}, \citenamefont {Skowronek}, \citenamefont {Spradlin},
  \citenamefont {Volovich},\ and\ \citenamefont {Weng}}]{Paranjape:2026htn}%
  \BibitemOpen
  \bibfield  {author} {\bibinfo {author} {\bibfnamefont {S.}~\bibnamefont
  {Paranjape}}, \bibinfo {author} {\bibfnamefont {M.}~\bibnamefont
  {Skowronek}}, \bibinfo {author} {\bibfnamefont {M.}~\bibnamefont {Spradlin}},
  \bibinfo {author} {\bibfnamefont {A.}~\bibnamefont {Volovich}}, \ and\
  \bibinfo {author} {\bibfnamefont {H.-C.}\ \bibnamefont {Weng}},\ }\href
  {\doibase 10.1007/JHEP09(2026)121} {\bibfield  {journal} {\bibinfo  {journal}
  {JHEP}\ }\textbf {\bibinfo {volume} {09}},\ \bibinfo {pages} {121} (\bibinfo
  {year} {2026})},\ \Eprint {http://arxiv.org/abs/2603.08670} {arXiv:2603.08670
  [hep-th]} \BibitemShut {NoStop}%
\bibitem [{\citenamefont {Capuano}\ \emph
  {et~al.}(2025{\natexlab{b}})\citenamefont {Capuano}, \citenamefont {Ferro},
  \citenamefont {Lukowski},\ and\ \citenamefont {Palazio}}]{Capuano:2025myy}%
  \BibitemOpen
  \bibfield  {author} {\bibinfo {author} {\bibfnamefont {M.}~\bibnamefont
  {Capuano}}, \bibinfo {author} {\bibfnamefont {L.}~\bibnamefont {Ferro}},
  \bibinfo {author} {\bibfnamefont {T.}~\bibnamefont {Lukowski}}, \ and\
  \bibinfo {author} {\bibfnamefont {A.}~\bibnamefont {Palazio}},\ }\href@noop
  {} {\  (\bibinfo {year} {2025}{\natexlab{b}})},\ \Eprint
  {http://arxiv.org/abs/2512.14859} {arXiv:2512.14859 [hep-th]} \BibitemShut
  {NoStop}%
\bibitem [{\citenamefont {Capuano}\ \emph {et~al.}(2026)\citenamefont
  {Capuano}, \citenamefont {Ferro}, \citenamefont {Lukowski}, \citenamefont
  {Palazio},\ and\ \citenamefont {Zhang}}]{Capuano:2026pgq}%
  \BibitemOpen
  \bibfield  {author} {\bibinfo {author} {\bibfnamefont {M.}~\bibnamefont
  {Capuano}}, \bibinfo {author} {\bibfnamefont {L.}~\bibnamefont {Ferro}},
  \bibinfo {author} {\bibfnamefont {T.}~\bibnamefont {Lukowski}}, \bibinfo
  {author} {\bibfnamefont {A.}~\bibnamefont {Palazio}}, \ and\ \bibinfo
  {author} {\bibfnamefont {Y.-Q.}\ \bibnamefont {Zhang}},\ }\href {\doibase
  10.1007/JHEP11(2026)010} {\bibfield  {journal} {\bibinfo  {journal} {JHEP}\
  }\textbf {\bibinfo {volume} {11}},\ \bibinfo {pages} {010} (\bibinfo {year}
  {2026})},\ \Eprint {http://arxiv.org/abs/2603.09965} {arXiv:2603.09965
  [hep-th]} \BibitemShut {NoStop}%
\bibitem [{\citenamefont {Glazer}\ and\ \citenamefont
  {Joyce}(2026)}]{Glazer:2026whh}%
  \BibitemOpen
  \bibfield  {author} {\bibinfo {author} {\bibfnamefont {D.}~\bibnamefont
  {Glazer}}\ and\ \bibinfo {author} {\bibfnamefont {A.}~\bibnamefont {Joyce}},\
  }\href@noop {} {\  (\bibinfo {year} {2026})},\ \Eprint
  {http://arxiv.org/abs/2609.05606} {arXiv:2609.05606 [hep-th]} \BibitemShut
  {NoStop}%
\bibitem [{\citenamefont {McLeod}\ \emph
  {et~al.}(2026{\natexlab{a}})\citenamefont {McLeod}, \citenamefont {Pokraka},\
  and\ \citenamefont {Ren}}]{McLeod:2026kpo}%
  \BibitemOpen
  \bibfield  {author} {\bibinfo {author} {\bibfnamefont {A.~J.}\ \bibnamefont
  {McLeod}}, \bibinfo {author} {\bibfnamefont {A.}~\bibnamefont {Pokraka}}, \
  and\ \bibinfo {author} {\bibfnamefont {L.}~\bibnamefont {Ren}},\ }\href@noop
  {} {\  (\bibinfo {year} {2026}{\natexlab{a}})},\ \Eprint
  {http://arxiv.org/abs/2606.13627} {arXiv:2606.13627 [hep-th]} \BibitemShut
  {NoStop}%
\bibitem [{\citenamefont {McLeod}\ \emph
  {et~al.}(2026{\natexlab{b}})\citenamefont {McLeod}, \citenamefont {Pokraka},\
  and\ \citenamefont {Ren}}]{McLeod:2026jpz}%
  \BibitemOpen
  \bibfield  {author} {\bibinfo {author} {\bibfnamefont {A.}~\bibnamefont
  {McLeod}}, \bibinfo {author} {\bibfnamefont {A.}~\bibnamefont {Pokraka}}, \
  and\ \bibinfo {author} {\bibfnamefont {L.}~\bibnamefont {Ren}},\ }\href@noop
  {} {\  (\bibinfo {year} {2026}{\natexlab{b}})},\ \Eprint
  {http://arxiv.org/abs/2603.25703} {arXiv:2603.25703 [hep-th]} \BibitemShut
  {NoStop}%
\bibitem [{\citenamefont {Baumann}\ \emph
  {et~al.}(2026{\natexlab{b}})\citenamefont {Baumann}, \citenamefont {Joyce},
  \citenamefont {Lee},\ and\ \citenamefont {Salehi~Vaziri}}]{Baumann:2026atn}%
  \BibitemOpen
  \bibfield  {author} {\bibinfo {author} {\bibfnamefont {D.}~\bibnamefont
  {Baumann}}, \bibinfo {author} {\bibfnamefont {A.}~\bibnamefont {Joyce}},
  \bibinfo {author} {\bibfnamefont {H.}~\bibnamefont {Lee}}, \ and\ \bibinfo
  {author} {\bibfnamefont {K.}~\bibnamefont {Salehi~Vaziri}},\ }\href@noop {}
  {\  (\bibinfo {year} {2026}{\natexlab{b}})},\ \Eprint
  {http://arxiv.org/abs/2604.08658} {arXiv:2604.08658 [hep-th]} \BibitemShut
  {NoStop}%
\bibitem [{\citenamefont {Chowdhury}\ \emph {et~al.}(2026)\citenamefont
  {Chowdhury}, \citenamefont {He}, \citenamefont {Su},\ and\ \citenamefont
  {Yang}}]{Chowdhury:2026dwm}%
  \BibitemOpen
  \bibfield  {author} {\bibinfo {author} {\bibfnamefont {C.}~\bibnamefont
  {Chowdhury}}, \bibinfo {author} {\bibfnamefont {S.}~\bibnamefont {He}},
  \bibinfo {author} {\bibfnamefont {Y.-X.}\ \bibnamefont {Su}}, \ and\ \bibinfo
  {author} {\bibfnamefont {D.}~\bibnamefont {Yang}},\ }\href {\doibase
  10.1007/JHEP08(2026)205} {\bibfield  {journal} {\bibinfo  {journal} {JHEP}\
  }\textbf {\bibinfo {volume} {08}},\ \bibinfo {pages} {205} (\bibinfo {year}
  {2026})},\ \Eprint {http://arxiv.org/abs/2604.26421} {arXiv:2604.26421
  [hep-th]} \BibitemShut {NoStop}%
\end{thebibliography}%

\end{document}